\documentclass{aastex701}

	\usepackage{mathtools}

	\usepackage{soul}
	\usepackage{cancel}
	
	\hypersetup{
		colorlinks=true,
		urlcolor=blue
	}
\begin{document}
			
			\title{Electromagnetic Emission of an Isolated White Dwarf Resulting from Binary White Dwarfs Merger}

			\author[gname=Yanchang, sname=Cheng]{Yanchang Cheng}
			\affiliation{Department of Astronomy, School of Physics, 
				Huazhong University of Science and Technology, 
				Wuhan, Hubei 430074, China}
			\email[show]{yccheng@hust.edu.cn}
			
			\author[gname=Jumpei, sname=Takata]{Jumpei Takata}
			\affiliation{Department of Astronomy, School of Physics, 
				Huazhong University of Science and Technology, 
				Wuhan, Hubei 430074, China}
			\email[show]{takata@hust.edu.cn}

			\begin{abstract}
				Double white dwarf (DWD) mergers accompanied by ejection of matter may produce electromagnetic transients.
				We investigate the multi-wavelength radiation from dynamical ejecta with a mass $\sim 10^{-4}-10^{-3}M_{\odot}$ expelled during non-explosive DWD merger which leaves a massive, rapidly rotating and highly magnetized white dwarf (WD). The shock interaction between the ejecta and the magnetohydrodynamic (MHD) wind from the merger remnant is considered.
				We model the homologous expansion and radiative diffusion of the ejecta, considering energy injection given by shock heating. The Rosseland mean opacity depending on local density and temperature is adopted. Our model with CO-rich ejecta gives two distinct emission phases. The early emission is dominated by thermal cooling of the optically thick ejecta, with a bolometric luminosity of $\sim 10^{39}~{\rm erg~s^{-1}}$, whereas the shock heating power is approximately $10^{36}~{\rm erg~s^{-1}}$. As the ejecta expands and becomes optically thin, the shock powered emission after reprocessing emerges in the infrared band, and later faint soft X-ray emission with luminosity of $\sim 10^{34}{~\rm erg~s^{-1}}$ from reverse shock becomes visible around $10^8{~\rm s}$ after merger.
				The optical transient reaches a peak absolute AB magnitude of $M_{\rm AB}\simeq -8.7$ at approximately $5\times10^{4}~{\rm s}$ after merger. Under the adopted merger rate of DWD and survey strategy, the estimated detection rates in the $g$-band for the Zwicky Transient Facility and the Vera C. Rubin Observatory's Legacy Survey of Space and Time are of order of $\sim 0.1$ and $\sim 10-100$ per year, respectively.

			\end{abstract}
			
		\keywords{White dwarf stars --- Stellar mergers --- Radiative processes --- Transient sources }

		
		\section{Introduction}
		Double white dwarf (hereafter DWD) binaries are common end products of the evolution of low-mass binary stars. For sufficiently compact systems, gravitational-wave radiation continuously removes orbital energy and angular momentum, ultimately leading to a DWD merger. There are generally  three possible outcomes  of a  DWD merger: a Type Ia supernova (hereafter SN Ia), a neutron star (hereafter NS) or an isolated white dwarf (hereafter WD) \citep{1984ApJ...277..355W,1990ApJ...348..647B,2012ApJ...746...62R,2012ApJ...748...35S,2016MNRAS.463.3461S,2018ApJ...857..134B}. The Galactic DWD merger rate is estimated to be  approximately 4.5-7 times the specific SN Ia rate, which implies that  most DWD mergers result in  non-explosive outcomes~ \citep{2018MNRAS.476.2584M}. 
		
		Hydrodynamic simulations show that during non-explosive DWD merger, the less massive WD is tidally disrupted first, with approximately half mass forming an envelope of the primary WD
		and the remaining mass forming a disk. The merger remnant thus generally consists of a rigidly rotating isothermal core surrounded by the  hot envelope and  disk, together with a small amount ($\sim 10^{-4}-10^{-2}~M_{\odot}$) of unbound material \citep{1990ApJ...348..647B,2004A&A...413..257G,2011ApJ...737L..34L,2013ApJ...767..164Z,2014MNRAS.438...14D}. During the initial dynamical phase, a viscosity evolution driven by magnetohydrodynamic (MHD) instabilities  redistributes angular momentum on a timescale much shorter than the subsequent  thermal evolution, and drives the remnant towards a nearly spherical, uniformly rotating structure. \citep{2012ApJ...748...35S,2012MNRAS.427..190S,2013ApJ...773..136J}.  The heating by viscous dissipation and subsequent Kelvin-Helmholtz contraction may trigger off-center nuclear burning, and results in a formation of a WD or core collapse. It has also been suggested that the convective and differentially rotating post-merger  product  may  amplify the magnetic field
		to form a highly magnetized WD~\citep{2012ApJ...749...25G,2013ApJ...773..136J,2024MNRAS.528.6056H}. During a subsequent evolution on  a  thermal timescale of
		$\sim 10^{4-5}~{\rm yr}$,  the merger product remains hot and produces a radiation luminosity of the order of the
                Eddington value \citep{2012MNRAS.427..190S,2016MNRAS.463.3461S,2022MNRAS.512.2972W}, which may lead to the launching of an MHD wind~ \citep{2025MNRAS.539.3013C}.

                Recent observations have revealed a number of isolated massive, rapidly rotating and highly magnetized WDs which may be produced by non-explosive DWD mergers. For example, ZTF J190132.9+145808.7 and SDSS J221141.8+113604.4 each have
		a mass of $\sim 1.3M_{\odot}$.  ZTF J190132.9+145808.7  has a spin period
		of $P_{\rm WD}\sim 416~{\rm s}$ and a magnetic field of
		$B_{\rm WD}\sim (6-9)\times 10^8{~\rm G}$, while SDSS J221141.8+113604.4
		has  $P_{\rm WD}\sim 70~{\rm s}$ and $B_{\rm WD}\sim 1.5\times 10^7~{\rm G}$ ~\citep{2021ApJ...923L...6K,2021Natur.595...39C}.
		In addition, WD J005311, which is another candidate of the DWD merger product,  may be  a hot WD exhibiting a fast outflow with a velocity $\sim 16,000~{\rm km~s^{-1}}$, and it is surrounded by a mid-infrared nebula~\citep{2019Natur.569..684G}. \cite{2019ApJ...887...39K} proposed that the mid-infrared nebula around J005311 is
		powered by a fast-spinning and highly magnetized central WD. Whereas~\cite{2020A&A...644L...8O} suggested that the source was associated with a possible SN Iax event, in which electron captures might eventually trigger its collapse into an NS.

		The small amount of unbound material ejected during non-explosive DWD merger may produce an electromagnetic transient. \cite{2019JCAP...03..044R}  predicted that the ejecta becomes transparent at optical wavelengths $\sim$7 days after the merger,  with a luminosity of $10^{41}-10^{42} {~\rm erg~s^{-1}}$, and the X-ray emission becomes visible around 150-200 days post-merger with a luminosity of $10^{39}{~\rm erg~s^{-1}}$.  \cite{2023ApJ...958..134S} characterized the optical transient from DWD merger which leaves a stable sub-Chandrasekhar WD, and predicted that the optical  transient has a peak luminosity of the order of
		$10^{40}-10^{41}~{\rm erg~s^{-1}}$ at $1-10$ days post-merger. They also estimated that the Vera C. Rubin Observatory’s Legacy Survey of Space and Time (LSST) could detect several to a few  hundred such transients per year.
                More recently,  \cite{2026JHEAp..5300600R} considered a scenario  in which a non-explosive DWD merger produces an NS, and
                estimated LSST detection rates ranging $10^2-10^6~{\rm yr^{-1}}$, depending on the heating rate due to the dipole radiation process.   Despite these  theoretical predictions,  a solid observational identification of the electromagnetic transient
		from a DWD merger has not yet been achieved, although the observations have provided
		evidence for the presence of DWD merger products.
		Further theoretical investigation is  therefore
		required to establish the electromagnetic signatures of DWD mergers and
		to predict future observations. 
		
		In this work, we investigate the electromagnetic emission from the dynamical ejecta expelled during a non-explosive DWD merger which produces a rapidly rotating and highly magnetized WD.
		We propose the  model  that the newly  born magnetized WD launches an MHD wind, whose interaction with the ejecta creates a shock. We model the dynamical evolution and radiative transfer of the ejecta, considering thermal energy injection from the shock, whereas
		previous studies have discussed energy injection due to fallback accretion or the spin-down of the compact object. 
		This paper is organized as follows. Section~\ref{sec:2} presents our treatment of the dynamical and thermal evolution of the ejecta, the launching of the MHD wind from newly born WD and the interaction between the MHD wind and the ejecta.
                Section~\ref{sec:3} presents the predicted light curves in
		multi-wavelength bands. Section~\ref{sec:4} discusses the prospects for multi-wavelength observations and compares
                our results with previous studies. Section~\ref{sec:5} summarizes our main results.
		
		\section{Theoretical model}
		\label{sec:2}
		We focus on the non-explosive DWD merger in which the total binary mass is below the Chandrasekhar mass, and discuss  a merger scenario in which the system ejects a mass of $\sim 10^{-4}$--$10^{-3}M_{\odot}$ \citep{2013ApJ...772....1R,2014MNRAS.438...14D} and leaves a stable  WD \citep{2012ApJ...749...25G,2013ApJ...773..136J}. We investigate the dynamical and thermal evolution of the ejecta and the resulting electromagnetic
		emission. In addition, we consider the MHD wind launched by the merger remnant \citep{2025MNRAS.539.3013C} and its interaction with the surrounding ejecta. We calculate the temporal evolution of the resulting radiative luminosity and assess its detectability with current and future observational facilities.

		\subsection{Dynamics and thermal evolution of ejecta}
		\label{sec:dyn}
		During the final stage  of  the DWD merger, tidal interaction between the two WDs can lead to  (i) an ejection of matter
		from tidally disrupted WDs and (ii) the heating of more massive WD, which subsequently forms the   merger remnant. The ejection is expected to occur on a dynamical  timescale of $t_{\rm dy}\approx \sqrt{R^3/GM}\sim2.7{~\rm s}~ (R/ 10^9~{\rm cm})^{3/2}(M/M_{\odot})^{-1/2}$, where $R\sim 10^9~{\rm cm}$ is the characteristic size of the binary at the time of the merger. The corresponding characteristic velocity of the ejecta is
		$v_{\rm ej}\approx \sqrt{2GM/R}\sim 5\times 10^8({~\rm cm~s^{-1}})(R/10^{9}{~\rm cm})^{-1/2}(M/M_\odot)^{1/2}$. It has been argued that the heating process lifts  the degeneracy
		of the outer part of the merger remnant~\citep{2012ApJ...748...35S,2012MNRAS.427..190S,2013ApJ...773..136J,2014MNRAS.438..169B,2025MNRAS.539.3013C}. Consequently, the  remnant experiences a giant phase, in which the envelope
		expands  to a radius $R_{\rm env}\ge 10^{10}~{\rm cm}$. The early post-merger evolution may therefore be expected to involve complex interactions between the expanding merger remnant and the ejected material. In this study, therefore, we begin our treatment of the ejecta at a later time
		$t_0\sim 100~{\rm s}$, by which time the ejecta  (and maybe merger remnant) have substantially expanded to $R_{\rm env}\sim 10^{10}~{\rm cm}$. We then assume that subsequent evolution of the ejecta is described by a homologous expansion flow.
		
		For a homologous expansion,  the radial position of each fluid element is given by 
		\begin{equation}
			r(t)=vt
			\label{eq:vt}
		\end{equation}
		where $v$ denotes the velocity of that fluid element and remains constant during the homologous expansion. We assume that
		by $t_0$, the merger remnant has expanded to a radius of $R_{\rm env}\sim 10^{10}~{\rm cm}$, and the typical ejecta speed is $v_{\rm ej}\approx \sqrt{2GM/R_{\rm env}}\sim 1.6\times 10^8({~\rm cm~s^{-1}})(R_{\rm env}/10^{10}{~\rm cm})^{-1/2}(M/M_\odot)^{1/2}$. At $t=t_0$, we assume that
		the ejecta occupy the radial range  $r(t_0)\in [r_{\rm 0,min},r_{\rm 0,max}]$, where $r_{\rm 0,min}$ and $r_{\rm 0,max}$
		express the inner and outer radii of the ejecta, respectively,  from the center of the merger product. As fiducial  values,
		we adopt $r_{\rm 0, min}=1.5\times10^{10}~{\rm cm}$ at $t_0=100$~s for the inner boundary, corresponding
		to a minimum velocity of  $v_{\rm min}=r_{\rm 0,min}/t_0=1.5\times10^8~{\rm cm~s^{-1}}$.
		For the  outer boundary, we adopt $r_{\rm 0,max}=3\times 10^{10}~{\rm cm}$, corresponding to a maximum velocity of $v_{\rm max}=3\times 10^8{~\rm cm~s^{-1}}$. The influence of the model parameters on the emission from the ejecta is discussed in section~\ref{sec:depend}.
		
		For homologous expansion, the mass distribution in velocity space is often adopted as a power-law  form of~\citep{1982ApJ...258..790C,1999ApJS..120..299T,1999ApJ...510..379M,2017LRR....20....3M,2017Natur.551...80K}
		\begin{equation}
			\frac{dm}{dv_{\rm e}}=Kv_{\rm e}^{-\alpha}
			\label{eq:dm}
		\end{equation}
		where $K=(1-\alpha)M_{\rm ej}[v_{\rm max}^{1-\alpha}-v_{\rm min}^{1-\alpha}]^{-1}$ is the normalized coefficient determined from  $M_{\rm ej}=\int^{v_{\rm max}}_{v_{\rm min}} (dm/dv_{\rm e}) dv_{\rm e}$. Combining  the relation that $dm=4\pi \rho_{\rm e} r^2 dr$ with equations~(\ref{eq:vt}) and~(\ref{eq:dm}), the density profile can be obtained as  
		\begin{equation}
			\rho_{\rm e}(v_{\rm e},t)=\frac{Kv_{\rm e}^{-(\alpha+2)}}{4\pi t^3},
			\label{eq:rho}
		\end{equation}
		indicating  $\rho\propto t^{-3}v_{\rm e}^{-(\alpha+2)}$. In studies of the supernova ejecta,
		a steep  density profile with $\alpha>3$ is commonly adopted, with a typical value of $\alpha\approx5-10$~\citep{1982ApJ...258..790C,1999ApJ...510..379M,1999ApJS..120..299T}, indicating a greater fraction of the ejecta mass at lower velocity components.  In double NS mergers, \cite{2017LRR....20....3M} adopt  $\alpha\approx 4$ during the stage of mass accumulation, and~\cite{2017Natur.551...80K} assume  $\alpha\approx 8$ in the outer high speed tail of the ejecta.
		In this study, we adopt $\alpha\approx 3$ as the fiducial value and discuss the dependence of the emission from the
                ejecta on $\alpha$ in section~\ref{sec:depend}.
		
		To obtain the thermal evolution  of the ejecta, we solve the first law of thermodynamics,
		\begin{equation}
			\frac{\partial \varepsilon}{\partial t}=-P\frac{\partial}{\partial t}\left(\frac{1}{\rho_{\rm e}}\right)-\frac{\partial L}{\partial m}+h_{\rm inj},
			\label{eq:first}
		\end{equation}
		where $\varepsilon(r,t)$ is the specific internal energy, $P(r,t)$ is the pressure, and $L(r,t)$ is the rate at which radiative energy flows outward through a spherical surface at radius $r$. The first term on the right hand side represents adiabatic cooling due to expansion, the second term describes radiative transport  due to the temperature gradient and the third term represents the energy deposition  due to the interaction between the MHD wind and the inner part of the ejecta (Section~\ref{sec:shock}), respectively. In this study, we consider contributions from both
		the ideal gas and radiation to the specific internal energy ,
		\begin{equation}
			\varepsilon=\frac{3}{2}\frac{k_{\rm B} T}{\mu m_{\rm \mu}}+\frac{aT^4}{\rho},
			\label{eq:internal}
		\end{equation}
		where $k_{\rm B}$ is the Boltzmann constant, $\mu$ is the mean molecular weight, $m_{\rm \mu}$ is the atomic mass unit
		and $a$ is the radiation constant.  The corresponding pressure is 
		\begin{equation}
			P=\frac{\rho k_{\rm B} T}{\mu m_{\rm \mu}}+\frac{1}{3}aT^4.
		\end{equation}
		We calculate  the radiative luminosity by adopting a  grey flux-limited diffusion approximation~\citep{1981ApJ...248..321L,2011ApJ...729...61B}, in which the luminosity is given by 
		\begin{equation}
			L=-(4\pi r^2)^2\frac{\lambda_{\rm FL} a c}{3\kappa_{\rm R}}\frac{\partial T^4}{\partial m},
			\label{eq:L}
		\end{equation} 
		where $\kappa_{\rm R}$ is the Rosseland mean opacity. In addition, we apply the flux limiter expressed by  
		\begin{equation}
			\lambda_{\rm FL}=\frac{6+3Q}{6+3Q+Q^2}
			\label{eq:lambda}
		\end{equation}
		with
		\begin{equation}
			Q=\frac{4\pi r^2}{\kappa_{\rm R} T^4}\left\lvert \frac{\partial T^4}{\partial m}\right\rvert
			\label{eq:R}
		\end{equation}
		In the optically thick limit where  $Q\to 0$, the flux limiter approaches unity ($\lambda_{\rm FL}\to 1$), and the luminosity in equation~(\ref{eq:L}) reduces to the  conventional radiative diffusion approximation.
		In the optically thin limit ($Q\gg 1$), we have  $\lambda_{\rm FL}\to 3/Q$, and the luminosity
		approaches the free-streaming limit of  $L\sim 4\pi r^2 ac T^4$.
%The flux limiter therefore prevents a superluminal diffusive flux.
		
		\subsection{Shock interaction between stellar wind and ejecta}
		\label{sec:shock}
		In previous studies of the DWD merger ejecta~\citep[e.g.][]{2019JCAP...03..044R,2023ApJ...958..134S,2026JHEAp..5300600R}, it has been argued that energy is deposited into the ejecta due to the presence of  fallback accretion on to the merger remnant. In this study, on the other hand, we propose that
		the hot merger remnant   may launch an MHD wind during its hot and rapidly rotating phase~\citep{2025MNRAS.539.3013C} and a shock may form due to the interaction of the MHD wind with the ejecta~\citep{2019ApJ...887...39K,2024ApJ...963...26Z}.
		
		\subsubsection{MHD wind from merger remnant}
		\cite{2025MNRAS.539.3013C} proposed  that a hot, rapidly rotating and magnetized DWD merger remnant may launch an MHD wind during its giant phase. The remnant possesses an extended envelope with a radius $>10^{10} {~\rm cm}$
		and a surface luminosity around the Eddington value. The MHD wind can be launched  when  the slow-point condition is  satisfied in the envelope, and its mass-loss rate is given by  $\dot{M}_{\rm w}=4\pi R_{\rm S}^2 \rho(R_{\rm S})c_{\rm S} (R_{\rm S})$, where $R_{\rm S}$ and $c_{\rm S}$ are the slow-point radius and the local sound speed, respectively. \cite{2025MNRAS.539.3013C} show that the mass-loss rate can reach  $\dot{M}_{\rm w}\sim  10^{20}-10^{22} {~\rm g~s^{-1}}$.
		Beyond the slow point, the rotational and magnetic energies are  converted into  the kinetic energy of wind. The characteristic terminal velocity of the MHD wind is given by the Michel velocity of~\citep{1969ApJ...158..727M}
		\begin{equation}
			V_{\rm M} =(\Phi_{\rm B}^2\Omega_{\rm WD}^2/\dot{M}_{\rm w})^{1/3}\sim 7.3\times 10^8 \left(\frac{\Phi_{\rm B}}{10^{25}~{\rm G~cm^2}}\right)^{\frac{2}{3}}\left(\frac{P_{\rm WD}}{100~{\rm s }}\right)^{\rm -\frac{2}{3}}\left(\frac{\dot{M}_{\rm w}}{10^{21}~{\rm g~s^{-1}}}\right)^{-\frac{1}{3}}
		\end{equation}
		where $\Phi_{\rm B}$ is the radial magnetic flux and $\Omega_{\rm WD}$ is the angular speed of WD. The distance to the Alf\'{v}en point, where the wind almost reaches the terminal speed,  is approximately represented
		as $R_{\rm A}\sim \sqrt{3/2}V_{\rm M}/\Omega_{\rm WD}\sim 1.4\times10^{10}~{\rm cm}[V_{\rm M}/(7.3\cdot 10^8 {~\rm cm~s^{-1}})][P_{\rm WD}/(100~{\rm s})]$ in the non-relativistic wind regime. 
		In strong magnetized case of $\Phi_{\rm B}\sim 10^{25} {~\rm G~cm^2}$, the terminal speed of wind is around $10^{8}{~\rm cm~s^{-1}}$ and $R_{\rm A}$ is around $1.5\times 10^{10} {~\rm cm}$. The properties of the MHD wind  evolve on a thermal timescale of the merger remnant, which is of order  $10^4$~years. Since the present study  focuses on the initial several years after merger, we assume that both mass-loss rate and the terminal speed remain constant over the period.
		
		In our calculation, we adopt a constant  wind velocity with radial distance. This  approximation is
		due to the fact that the Alf\'{v}en point of the wind from the strongly magnetized merger remnant  is located
		in the vicinity of the stellar surface~\citep{2025MNRAS.539.3013C} and the wind likely reaches the terminal speed when it interacts with
		the ejecta.  The density of the unshocked wind at radial distance  $r$ is
		\begin{equation}
			\rho_{\rm w}(r)=\frac{\dot{M}_{\rm w}}{4 \pi r^2 v_{\rm w}}.
		\end{equation}
		In the following calculation, we assume a mass-loss rate of  $\dot{M}_{\rm w}=10^{22} {~\rm g~s^{-1}}$ and a terminal speed of $v_{\rm w}=2\times 10^8 {~\rm cm~s^{-1}}$.

		\subsubsection{Dynamics of the shock}
		\label{sec:dynshock}
		Our model assumes that the wind velocity is larger than the velocity of the inner ejecta,  $v_{\rm w}>v_{\rm min}$, indicating the MHD wind catches up with the slow inner ejecta. The interaction may drive a forward shock that propagates  into the ejecta with a speed of $v_{\rm f}$, while a reverse shock propagates back into the wind with a speed of $v_{\rm r}$. To discuss energy deposition into the ejecta from the shock, we assume that a substantial fraction of the shock energy is thermalized in the shocked plasma. In addition, we explore the {\it hydrodynamic} shock to calculate the thermal emission, although the wind is launched and accelerated through the MHD process. This approximation is motivated by the fact that near and beyond the Alf\'{v}en radius, the kinetic energy flux is comparable to the magnetic energy flux and becomes more important as the wind approaches the terminal speed~\citep{1999isw..book.....L}. Consequently, the hydrodynamic treatment  may  reasonably describe both the thermal emission from the shock
		and the energy deposition into the ejecta. 
		
		\begin{figure*}[ht!]
			\centering\leavevmode
\includegraphics[width=0.85\linewidth,clip]{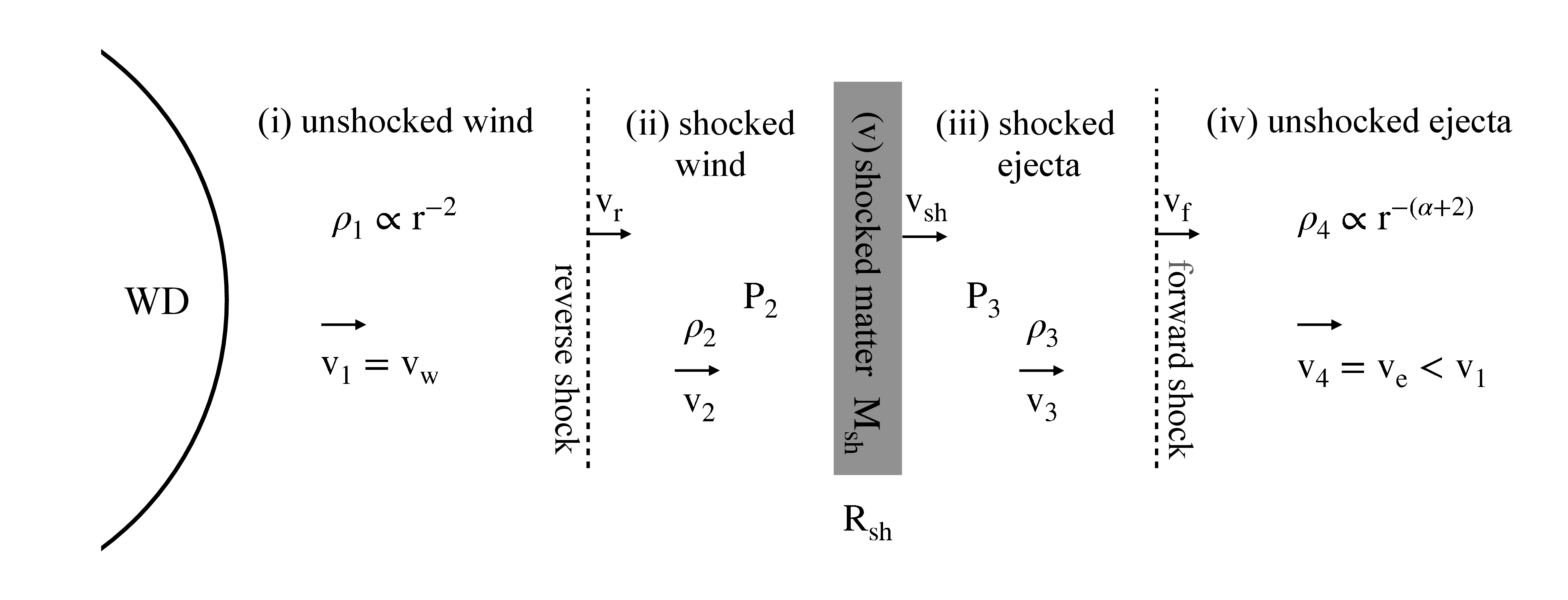}
			\caption{Schematic picture of the shock interaction between wind and ejecta.}
			\label{fig:schematic}
		\end{figure*}

		To describe the dynamics of the shock region, we adopt the one-dimensional model described by  \cite{2014MNRAS.442..713M}, who applied this model to discuss the interaction between fast and slow ejecta of nova.  Figure~\ref{fig:schematic} illustrates the geometry of the shock discussed in this paper, and shows that  the shock region is divided into five distinct parts, labeled (i)-(v); (i) {\it unshocked wind}  with density $\rho_1=\rho_{\rm w}$ and constant velocity $v_1=v_{\rm w}$; (ii) {\it shocked wind} with density $\rho_2$ and velocity $v_2$; (iii) {\it  shocked ejecta} with density $\rho_3$ and  velocity $v_3$; (iv) {\it unshocked ejecta} with density $\rho_4=\rho_{\rm e}(v_{\rm e},t)$ and velocity $v_4=v_{\rm e}$, which are given by equations~(\ref{eq:rho}) and~(\ref{eq:vt}), respectively; and  (v) {\it the shell of shocked matter} separating regions (ii) and (iii). We denote $M_{\rm sh}$ as the total mass in region (v). The evolution of the total mass and momentum of the shocked matter may be described by~\citep{2014MNRAS.442..713M}
		\begin{equation}
			\frac{dM_{\rm sh}}{dt}=\dot{M}_{\rm w}(\frac{v_1-v_{\rm r}}{v_1})+4\pi R_{\rm sh}^2 \rho_4 (v_{\rm f}-v_4)
			\label{eq:msh}
		\end{equation}
		\begin{equation}
			\frac{d}{dt}(M_{\rm sh}v_{\rm sh})=\dot{M}_{\rm w}(v_1-v_{\rm r})+4\pi R_{\rm sh}^2\rho_4v_4(v_{\rm f}-v_4)
			\label{eq:mvsh}
		\end{equation}
		where $R_{\rm sh}$ is the radial distance to the shell and $v_{\rm sh}=dR_{\rm sh}/dt$ is the velocity of the shell.
		In this study, we assume that the shock region is geometrically thin compared with its radial distance and approximate that
		$v_{\rm f}=v_{\rm s}=v_{\rm sh}$. Under this thin-shell approximation with
		$v_4<v_{\rm sh}<v_1$, equations~(\ref{eq:msh}) and (\ref{eq:mvsh}) imply that
		the shock speed tends to approach a value,
		\begin{equation}
			v_{\rm sh}=\frac{v_1\sqrt{\rho_1}+v_4\sqrt{\rho_4}}{\sqrt{\rho_1}+\sqrt{\rho_4}}
			\label{eq:vsh}
		\end{equation}
		at which the pressure forces  in regions (i) and (iv) are in balance.  For $\rho_4\sim 10^{-1} {~\rm g~cm^{-3}}\gg \rho_1\sim 10^{-8}{~\rm g~cm^{-3}}$ in our case,
		we find that the shock speed approaches  $v_{\rm sh}\sim v_4$. Consequently, the Mach number for the forward shock,
		which may be expressed as $\mathcal{M}_{\rm f}=|v_{\rm f}-v_4|/c_{\rm s}$,
		with $c_s\sim \sqrt{k_{\rm B} T_4/m_{\rm p}}$ being the sound speed of unshocked ejecta,  becomes  smaller than unity, 
		$\mathcal{M}_{\rm f}\lesssim 1$. This  indicates  that the forward shock, if present, is a  weak shock.
		For the reverse shock, on the other hand, $v_{\rm r}\sim v_{\rm sh}<v_{\rm w}$, which can result in  a strong shock.  Within the framework of our model, the radiative power of the forward shock is therefore much weaker than that of the reverse shock. In the following discussion,  we thus consider
		only the emission from the reverse shock.

		We adopt the Rankine-Hugoniot relation in the strong shock limit with the specific heat ratio of $\gamma=5/3$. For the reverse shock, we obtain 
		\begin{eqnarray}
			&&  \frac{\rho_2}{\rho_1}=4 \\
			&&  \rho_1 (v_1-v_{\rm r})= \rho_2 (v_2- v_{\rm r}) \\
			&&P_2=\rho_1(v_1-v_{\rm r})^2-\rho_2(v_2-v_{\rm r})^2.
		\end{eqnarray}
		The rate of thermal energy converted from  mechanical energy by the reverse shock is
		\begin{equation}
			\dot{E}_{\rm r}\approx 4\pi R_{\rm sh}^2(v_2-v_{\rm r})\times \frac{3}{2}P_2,
			\label{E_r}
		\end{equation}
	   The radiative properties of the flow immediately behind the shock depend on cooling efficiency,
		which is  characterized by the parameter  $\eta=t_{c}/t_{\rm dyn}$ with
		$t_{\rm c}$ and $t_{\rm dyn}$ being  the free-free cooling timescale and the dynamical timescale,
		respectively. The free-free cooling timescale is calculated from
		$t_{\rm c}=u/(n^2 \Lambda_{\rm ff})$, where $u=P/(\gamma-1)=3nk_{\rm B}T/2$ is the thermal energy density and
		$\Lambda_{\rm ff}\simeq \Lambda_0 T^{1/2}$ with  $\Lambda_0=2\times 10^{-27} {~\rm erg~cm^3~s^{-1}~K^{-1/2}}$. The
		dynamical timescale is calculated from 
		$t_{\rm dyn}=R_{\rm sh}/v_{\rm sh}$. For $\eta\ll 1$, the shock is radiative and cooling behind shock is efficient, where the reverse shock radiative luminosity $L_{\rm r}\simeq \dot{E}_{\rm r}$, while for
		$\eta\gg1$, the shock is adiabatic and cooling is inefficient, where $L_{\rm r}\simeq 2\dot{E}_{\rm r}/(5\eta)$. To treat both radiative and adiabatic shock emission, we adopt the radiative luminosity as
		\citep{2014MNRAS.442..713M}
		\begin{equation}
			L_{\rm r}=\frac{\dot{E}_{\rm r}}{1+5\eta/2}.
			\label{L_r}
		\end{equation}
		The radiation from the reverse shock will emerge primarily  in the X-ray band with a characteristic temperature of  $k_{\rm B}T\sim m_{\rm p}(v_{\rm w}-v_{\rm r})^2/2\sim 5~{\rm keV}((v_{\rm w}-v_{\rm r})/10^8{~\rm cm~s^{-1}})^2$. This X-ray emission may be absorbed by the matter inside the shell of shocked matter (region (v) in Figure~\ref{fig:schematic}) as well as by the  ejecta. We therefore  express the optical depth as  $\tau_{\rm tot,X}\equiv \tau_{\rm sh,X}+\tau_{\rm ej,X}$, where the first and second terms correspond to the optical depth in the  shell of shocked matter and ejecta, respectively. For the  shell of shocked matter, we calculate the optical depth from   $\tau_{\rm sh,X}=\kappa_{\rm X} M_{\rm sh}/(4\pi R_{\rm sh}^2)$ with $M_{\rm sh}$ being the accumulated mass in the shell. For the ejecta, we adopt $\tau_{\rm ej,X}=\int_{R_{\rm sh}}^{r_{\rm max}}\kappa_{\rm X}\rho_{\rm ej}dr$. The X-ray opacity  $\kappa_{\rm X}$ is described in Section~\ref{sec:opacity}. Consequently, as a heating source in equation~(\ref{eq:first}), we assume that the energy is deposited at a rate
		$H_{\rm inj}=[1-{\rm exp}(-\tau_{\rm tot,X})]L_{\rm r}$ at the inner boundary of the ejecta.

		\subsection{Opacity}
		\label{sec:opacity}
		To solve energy transfer equation~(\ref{eq:L}), we use publicly available opacity tables for 
		two different compositions:  a He-rich mixture with $(X_{\rm H},Y_{\rm He},Z)=(0,0.999,0.001)$ and a CO rich mixture with $(X_{\rm C},X_{\rm O},Z)=(0.4,0.599,0.001)$.
		As the ejecta expands, the temperature rapidly decreases. To cover a wide temperature range
		of the temperature of the ejecta,  we divide the temperature range  into several regimes and adopt an appropriate opacity table for each regime.

		\paragraph{He-rich mixture} For high temperature regime ($3.95<{\rm log~}T\leq8.7$),  we use Type~1 table of OPAL stellar opacities\footnote{\url{https://www.cita.utoronto.ca/~boothroy/kappa.html}} together with the interpolating routine. For low temperature regime (${\rm log}~T< 3.8$), where atomic and molecular processes become increasingly important, we use AESOPUS tables\footnote{\url{https://stev.oapd.inaf.it/cgi-bin/aesopus}} generated for the same chemical composition~\citep{2009A&A...508.1539M}. In the range $3.8\leq {\rm log}~T\leq3.95$, we blend the opacities provided by  OPAL and  AESOPUS tables.   Following the blending method adopted in MESA~\citep{2011ApJS..192....3P}, the opacity is given by ${\rm log} \kappa_{\rm blend}=(1-w){\rm log}\kappa_{\rm AES}+w{\rm log}\kappa_{\rm OPAL}$, where $w(x)=(1-{\rm cos}(x\pi))/2$, and $x=({\rm log}T-3.8)/(3.95-3.8)$. Consequently, we adopt 
		\begin{equation}
			\log \kappa_{\text{tab}} = 
			\begin{cases} 
				\log \kappa_{\text{AES}} & {\rm log}~T<3.8, \\ 
				(1 - w) \log \kappa_{\text{AES}} + w \log \kappa_{\text{OPAL}} & 3.8\leq {\rm log}~T\leq3.95, \\ 
				\log \kappa_{\text{OPAL}} & {\rm log}~T>3.95.
			\end{cases}
			\label{eq:kappa}
		\end{equation}
		
		In a  low temperature regime ${\rm log}T\lesssim4$, the  He ions recombine to form neutral He atoms
		and the neutral fraction increases as the temperature decreases. As sufficiently low temperature, therefore, Rayleigh scattering may become the dominant source of opacity.
		The cross section of Rayleigh scattering is inversely proportional to the fourth power
		of wavelength, $\sigma(\lambda)\propto \lambda^{-4}$,  where  the  proportional factor is determined  from figure~8 in \cite{2018MNRAS.473..457R}. We calculate the corresponding  Rosseland mean opacity from
		\begin{equation}
			\frac{1}{\kappa_{\rm r}}=\frac{\int\frac{1}{\kappa(\lambda)}\frac{\
					\partial B_{\lambda}}{\partial T}d\lambda}{\int\frac{\partial B_{\lambda}}{\partial
					T}d\lambda}
			\label{eq:kr}
		\end{equation}
		where  $\kappa(\lambda)=\sigma(\lambda)/(\mu m_{\rm \mu})$ and $B_{\lambda}=2hc^2\lambda^{-5}[{\rm exp}[hc/(\lambda k_{\rm B} T)]-1]^{-1}$ is the  Planck function. We note that  AESOPUS already includes the Rayleigh scattering process for He molecules. However, at extremely low temperature (${\rm log}~T\sim 3$),  the opacity provided by AESOPUS 
		is substantially smaller than the value calculated from equation (\ref{eq:kr}).
		We find that adopting such
		a small opacity from  AESOPUS leads a numerical instability, preventing us from obtaining physically reasonable results.  We therefore adopt the opacity $\kappa_{\rm R}={\rm max}(\kappa_{\rm tab}, \kappa_{\rm r})$ for ${\rm log}T<4$, where $\kappa_{\rm tab}$ and $\kappa_{\rm r}$ are  the opacities from tables and equation~(\ref{eq:kr}), respectively. 
		
		\paragraph{CO-rich mixture}
		We adopt  OPAL Type 2 table for the CO-enhanced model and AESOPUS tables to obtain the opacity
		$\kappa_{\rm tab}$ described by equation~(\ref{eq:kappa}). For low temperature regime (${\rm log}~T\sim 3$), Rayleigh scattering would be the major source of opacity, whereas AESOPUS  for the CO-rich component does not
		take into account for the  Rayleigh scattering process. We therefore adopt, for ${\rm log}~T\le 3.2$,
		the opacity $\kappa_{\rm R}={\rm max}(\kappa_{\rm tab},~\kappa_{\rm r})$,  for which  the proportional coefficient of the   cross section
 of Rayleigh scattering is adopted from Table 2 in \cite{2005JQSRT..92..293S}.
		
\begin{figure*}[ht!]
			\plotone{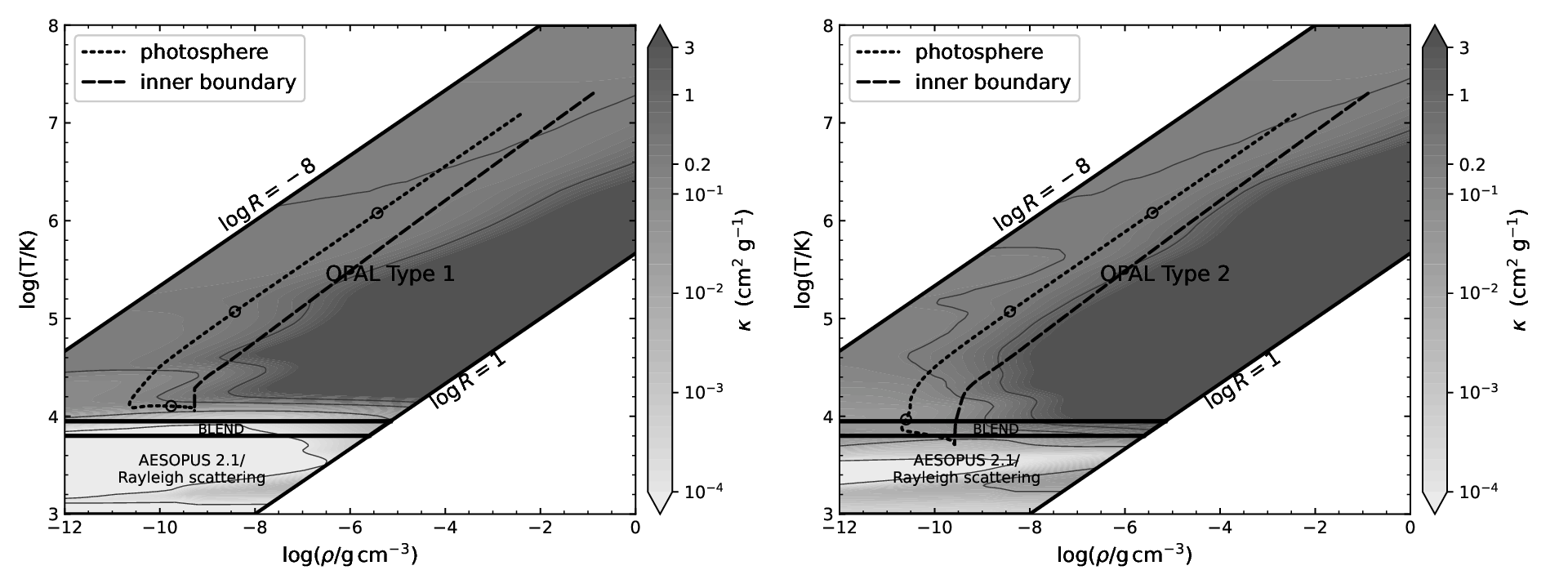}
			\caption{Rosseland mean opacity $\kappa_{\rm R}$ as a function of temperature and density for He-rich composition with $(X_{\rm H},Y_{\rm He},Z)=(0,0.999,0.001)$  (left panel) and CO-rich composition with $(X_{\rm C},X_{\rm O},Z)=(0.4,0.599,0.001)$ (right panel). $R$ is the composite parameter with $\log R=\log\rho -3\log T+18$. 
				The thick solid boundaries mark the OPAL domains, and "BLEND" denotes a smooth interpolation between OPAL and AESOPUS. In the low temperature regime ($10^4{~\rm K}$ for He-rich ejecta and $1.5\times 10^3{~\rm K}$ for CO-rich ejecta), we adopt $\kappa_{\rm R}={\rm max}(\kappa_{\rm tab},\kappa_{\rm r})$, where $\kappa_{\rm tab}$ and $\kappa_{\rm r}$ are the opacities from tables and Rayleigh scattering, respectively.
				The dotted and dashed black lines show the temperature-density profiles of photosphere and inner boundary of ejecta without shock heating in Section~\ref{sec:3.1}. The small circles mark the moments $t=10^3{~\rm s}$, $10^4{~\rm s}$ and $6\times10^4{~\rm s}$ from top to bottom.}
			\label{fig:opacity}
		\end{figure*}

		Figure~\ref{fig:opacity} shows contour plots of the opacity adopted in the current study  as a function of temperature and density for He-rich (left panel)  and CO-rich (right panel) compositions; the dashed and dotted lines in the figure show the typical evolutionary tracks of the inner boundary and photosphere of the ejecta, respectively, in our calculation.  We note that the Rosseland mean opacity adopted in our calculation is suitable for the optically thick case. As the ejecta expands and  becomes optically thin, the Planck mean opacity would  be  more adequate to describe radiative transfer. Nevertheless, we adopt grey flux-limited diffusion approximation and retain the Rosseland mean opacity in radiative transfer throughout calculation.
		\paragraph{X-ray opacity}
		To predict future X-ray observations, we will discuss the light curve in the soft X-ray bands. For this purpose, we adopt an energy dependent opacity  rather than the  Rosseland mean opacity, which is  determined by the temperature and density.
		We refer to the study by  \cite{1996ApJ...465..487V}, which calculated  photoionization cross sections and found that
		the  opacity in 0.1-10~keV energy bands is of the order of $\kappa_{\rm X}\sim10^2-10^4 {~\rm cm^2~g^{-1}}$. We therefore adopt a representative value of $\kappa_{\rm X}\approx10^3 {~\rm cm^2~g^{-1}}$ in our calculation. Given the uncertainty in the opacity,
                the predicted timescale for X-ray emission to emerge may vary by up to an order of magnitude.

		\subsection{Numerical method}
		\label{sec:2.4}
		\subsubsection{Basic equations}
		To numerically solve the radiative transfer of the ejecta, we divide the ejecta into $N$ shells of equal mass ${\rm d}m=M_{\rm ej}/N$.  Shell interfaces are indexed by $i=0,\ldots,N$, where $i=0$ and $N$ correspond to the inner and outer boundaries of the ejecta,
		respectively. We define $m_{i}=i{\rm d}m$ as the mass enclosed within the interface labeled by $i$; $m_0=0$ at the inner boundary  and $m_{ N}=M_{\rm ej}$ at the outer boundary.   For  homologous expansion, the velocity of the interface labeled by $i$ is given by 
		\begin{equation}
			v _{i}=\left[v _{\rm min}^{1-\alpha}+(v_{\rm max}^{1-\alpha}-v_{\rm min}^{1-\alpha})\frac{m _{i}}{M_{\rm ej}}\right]^\frac{1}{1-\alpha},
			\label{eq:vi}
		\end{equation}
		and its radius evolves  as $r _{i}(t)=v _{i}t$. The volume of the shell bounded by  $i$-th and $i+1$-th interfaces is
		\begin{equation}
			V _{i+\frac{1}{2}}(t)=\frac{4\pi}{3}\left[r _{i+1}^3(t)-r _{i}^3(t)\right]
		\end{equation}
		and the average density of one shell  is then given by
		\begin{equation}
			\bar{\rho}_{i+\frac{1}{2}}(t)=\frac{{\rm d}m}{V _{i+\frac{1}{2}}(t)}
		\end{equation}
		
		We rewrite the first-law of the thermodynamics of Equation~(\ref{eq:first}) in the Lagrangian description for each shell. Integrating Equation~(\ref{eq:first}) over the mass coordinate from $m_i$ to $m_{i+1}$ gives
		\begin{equation}
			\frac{dE_{i+\frac{1}{2}}}{dt}=-\int_{m_{i}}^{m_{i+1}} P\frac{\partial}{\partial t}\left(\frac{1}{\rho}\right) {\rm d}m
			-(L_{i+1}-L_i)+H_{\rm inj}\delta(i-0),~[{\rm for}~i=0,...,N-1]
			\label{eq:first1}
		\end{equation}
		where $E_{i+1/2}=\int_{m_i}^{m_{i+1}}\epsilon {\rm d}m$ and  $L_{i}$ is the luminosity passing through the interface  labeled by $i$. For the first term on the right hand side, we assume 
		that the pressure  does not significantly  vary over one shell and  adopt an average pressure,
		\[
		\int_{m_i}^{m_{i+1}} P\frac{\partial}{\partial t}\left(\frac{1}{\rho}\
		\right) {\rm d}m\sim P_{i+\frac{1}{2}}\frac{d}{dt}\int_{m_i}^{m_{i+1}} \left(\frac{1}{\rho}\right) {\rm d}m  =P_{i+\frac{1}{2}}\frac{dV_{i+{\frac{1}{2}}}}{dt}
		\]
		where 
		\begin{equation}
			P_{i+\frac{1}{2}}=\frac{\bar{\rho}_{i+\frac{1}{2}}k_{\rm B} \bar{T}_{i+\frac{1}{2}}}{\mu m_{\rm p}}+
			\frac{a \bar{T}^4_{i+\frac{1}{2}}}{3}.
		\end{equation}
		The average temperature of the shell
		is obtained from the relation
		\begin{equation}
			E _{i+\frac{1}{2}}=\frac{3}{2}\frac{{\rm d}m}{\mu m_{\rm p}} k_{\rm B}\bar{T} _{i+\frac{1}{2}}+a \bar{T}^4_{i+\frac{1}{2}}V _{i+\frac{1}{2}}.
			\label{eq:avetem}
		\end{equation}
		Finally,  the radiative luminosity transferring through the interface  labeled by $i$ is calculated from
		\begin{equation}
			L _{i}=-(4\pi r^2_{i})^2\frac{\lambda ac}{3\kappa_{i}}\frac{\bar{T}^4_{i+\frac{1}{2}}-\bar{T}^4_{i-\frac{1}{2}}}{{\rm d}m}
			\label{eq:li}
		\end{equation}
		For the innermost shell $(i=0)$, we set no energy transfer via  radiative diffusion process, $L_0=0$, but assume energy injection ($H_{\rm inj}$) from the shock. For the outermost shell, the escaping luminosity from the outer boundary $(L_{N})$,  is
		evaluated with the  flux limited prescription given by
		Equation~(\ref{eq:li}) and the outer boundary temperature extrapolated as $\bar{T}_{N+1/2}=2\bar T_{N-1/2}-\bar T_{N-3/2}$. To ensure the numerical accuracy during  the energy diffusion process of the ejecta,  we adopt a sufficiently small numerical  timestep ($\triangle t$)  constrained by the photon propagation speed,
                $\triangle t < \triangle r/c$ with $\triangle r$ the minimum thickness of the shell, and by diffusion stability conditions, $\triangle t< E/\dot{E}$. 
		
		\subsubsection{Radiation from photosphere}
		As the initial condition,  we assume that the internal energy of ejecta is of the order of the
		kinetic energy when the ejecta enters the homologous expansion phase, indicating
		\begin{equation}
			E_{i+\frac{1}{2}}(t_0)=\frac{1}{2}({\rm d}m)v_{i+\frac{1}{2}}^2
		\end{equation}
		where $v_{i+1/2}$ is calculated from Equation~(\ref{eq:vi}) with $m_{i+1/2}=(m_i+m_{i+1})/2$.
		As the ejecta expands, the photosphere shifts inward. We evaluate  the photosphere radius ($r_{\rm ph}$) from the condition $\tau(r_{\rm ph})=\int_{r_{\rm ph}}^{r_{\max}}\kappa\rho\,dr=1$, where $\kappa$ is the opacity
		described in Section~\ref{sec:opacity}. Numerically, we determine the position of the photosphere
		by linearly interpolating between two radii at two neighboring shell interfaces. Specifically, we calculate  $r_{\rm ph}=(1-\beta)r_{j}+\beta r_{j+1}$,
		where $r_{j+1}$ and $r_{j}$ are the radii at interfaces satisfying $\tau_{j}>1>\tau_{j+1}$, and we adopt the interpolation parameter  $\beta=(\tau_j -1)/(\tau_j -\tau_{j+1})$.
		In addition, we determine the bolometric luminosity of the photosphere from $L_{\rm bol}=(1-\beta)L_{j}+\beta L_{j+1}$. Consequently, the effective temperature is given by 
		\begin{equation}
			T_{\rm eff}(t)=\left[\frac{L_{\rm bol}(t)}{4\pi \sigma_{\rm SB}r^2_{\rm ph}(t)}\right]^{1/4}
		\end{equation}
		where $\sigma_{\rm SB}$  is the Stefan-Boltzmann cosntant. Using the Planck specific intensity
		$B_{\nu}(T)=(2\pi h\nu^3/c^2)({\rm e}^{h\nu/k_{\rm B} T}-1)^{-1}$, where $\nu$ is the frequency  of the electromagnetic wave,
		the blackbody luminosity in a specific band ($\nu_1<\nu<\nu_2$)
		is then  calculated  from
		\begin{equation}
			L_{\rm band}(t)=\int_{\nu_1}^{\nu_2}4\pi r^2_{\rm ph}(t)B_{\nu}(T_{\rm eff})d\nu
		\end{equation}
		
		As mentioned in Section~\ref{sec:dyn}, we begin our calculation at $t_0=100~{\rm s}$ and the initial inner and outer boundaries of ejecta are located at $r_{\rm min,0}=1.5\times 10^{10}~{\rm cm}$ and $r_{\rm max,0}=3\times 10^{10}{~\rm cm}$, corresponding to $v_{\rm min}=1.5\times 10^8~{\rm cm~s^{-1}}$ and $v_{\rm max}=3\times 10^8{~\rm cm~s^{-1}}$, respectively. We adopt an ejecta mass of $M_{\rm ej}=10^{-3}M_{\odot}$, a wind velocity of $v_{\rm w}=2\times 10^8{~\rm cm~s^{-1}}$, and a mass-loss rate of $\dot{M}_{\rm w}=10^{22}~{~\rm g~s^{-1}}$. We account for  the interaction between the ejecta and the MHD wind in the calculation from $t_0$.  We adopt an initial shocked matter mass of $M_{\rm sh,0}=10^{-8}M_{\odot}$ to avoid the numerical singularity. As discussed in Section~\ref{sec:dynshock}, the current model expects that the shock speed quickly approaches the critical speed $v_{\rm sh}=(v_1\sqrt{\rho_1}+v_4\sqrt{\rho_4})/(\sqrt{\rho_1}+\sqrt{\rho_4})$ (equation~(\ref{eq:vsh})), which is determined by the
		pressure balance across the contact discontinuity.  We therefore
		adopt the critical value  $v_{\rm sh}$ as the initial shock speed in our calculation.

		\section{RESULTS}
		\label{sec:3}
		In this section, we present the thermal evolution of ejecta and the dynamics of shock created by the interaction between
		the MHD wind and ejecta. We  present the predicted light curve of the bolometric
		luminosity  without and with shock heating in Sections~\ref{sec:3.1} and~\ref{sec:shock_result}, respectively. The dependence of
		the model parameters on the characteristic emission is discussed in Section~\ref{sec:depend}.
		\subsection{Emission without shock heating}
		\label{sec:3.1}

\begin{figure*}[ht!]
\plotone{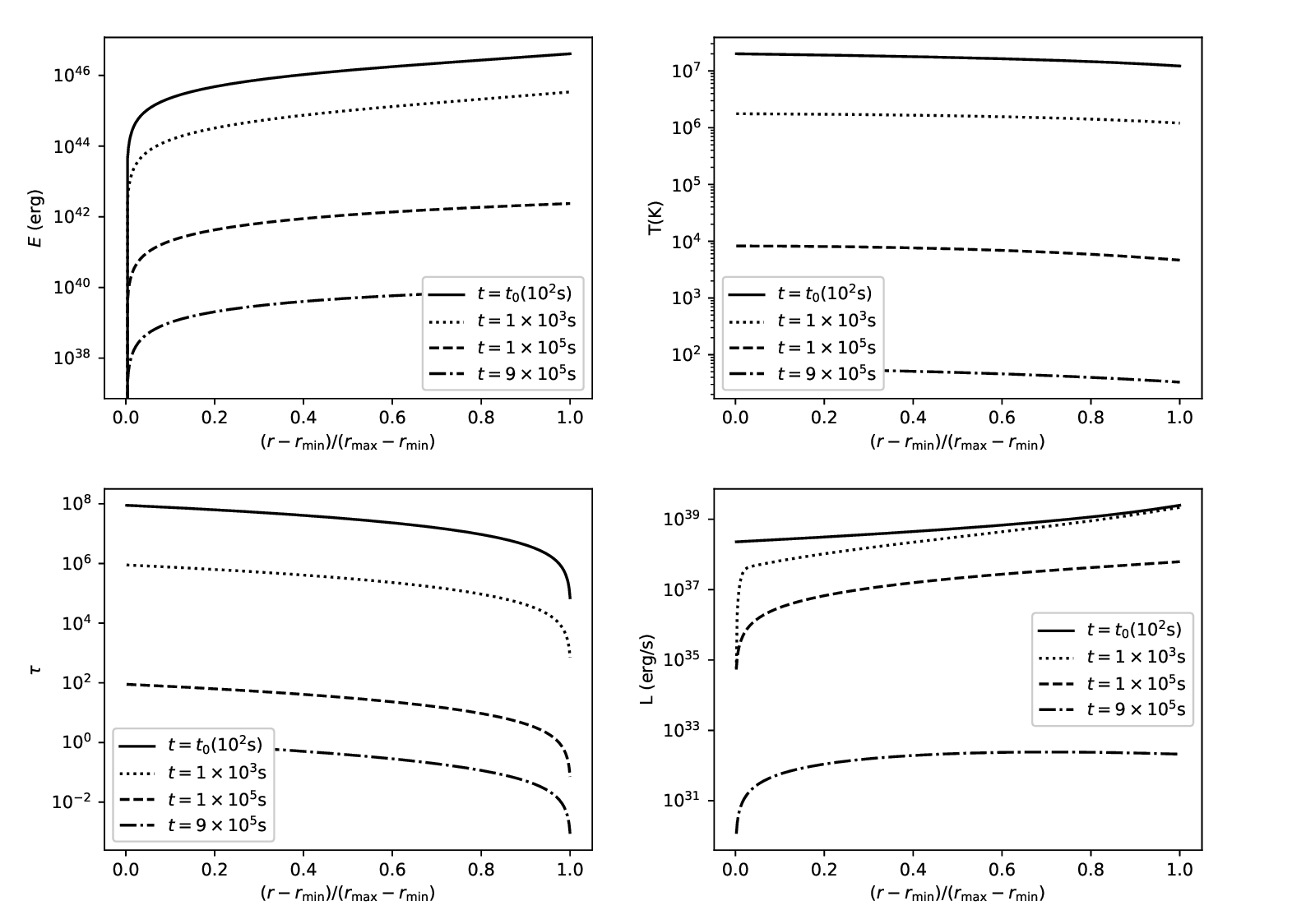}
\caption{Radial distribution of the enclosed internal energy $E$ (top left), temperature $T$ (top right), optical depth $\tau$ (bottom left) and radiative luminosity
  $L$ (bottom right) for ejecta at $t=t_0(10^2~{\rm s})$ (solid line), $t=1\times 10^3 {~\rm s}$ (dotted line), $t=1\times 10^5{~\rm s}$ (dashed line) and $t=9\times10^5~{\rm s}$ (dash-dotted line). 
  The results are for  a constant opacity $\kappa=0.2~{\rm cm^2~g^{-1}}$. The parameters are $v_{\rm min}=1.5\times 10^8~{\rm cm~s^{-1}}$,
                          $v_{\rm max}=3\times 10^8~{\rm cm~s^{-1}}$ and $M_{\rm ej}=10^{-3}M_\odot$ for the ejecta.
}
                        \label{fig:LT}
                \end{figure*}

		\begin{figure*}
			\plotone{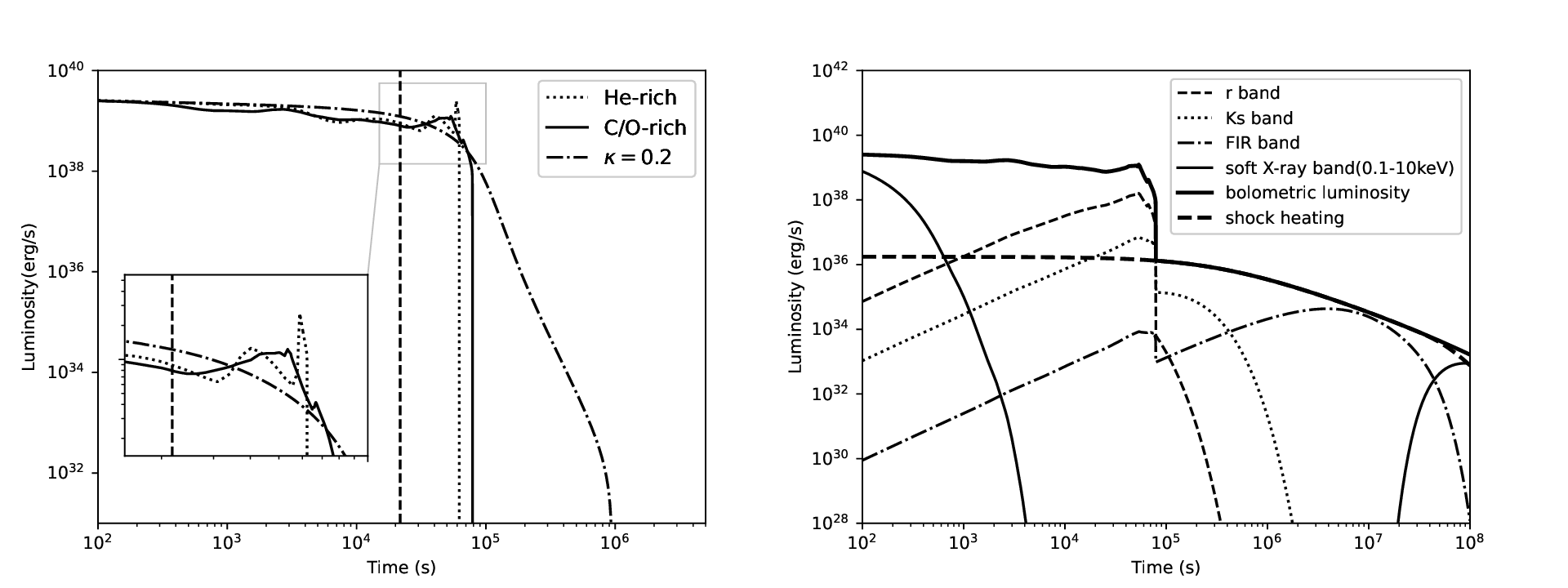}
			\caption{\emph{left}: Bolometric luminosity evolution of ejecta without shock heating for He-rich (dotted line), CO-rich (solid line) and constant opacity of $\kappa=0.2~{\rm cm^2~g^{-1}}$ (dash-dotted line) models. The vertical dashed line indicates the moment when photosphere begins to move inward for CO-rich model. \emph{right}: Multi-wavelength luminosity evolution of the CO-rich ejecta model with shock heating. The thick solid and dashed lines indicate
			  the bolometric luminosity and shock heating, respectively. The luminosity evolution of r band (thin dashed line), Ks band (thin dotted line), FIR band (dash-dotted line) and the soft X-ray band in 0.1-10keV (thin solid line) are also shown. The parameters of the ejecta are same as Figure~\ref{fig:LT}, and the MHD wind parameters are
                          $v_{\rm w}=2\times 10^8~{\rm cm~s^{-1}}$ and $\dot{M}_{\rm w}=10^{22}~{\rm g~s^{-1}}$.}
			\label{fig:LC}
		\end{figure*}
		
		First, we consider the case without shock heating $H_{\rm inj}=0$
		in Equation~(\ref{eq:first1}). In particular, to discuss the dependence of the expected light curve on the ejecta composition,  equivalently the opacity,  we  discuss three different opacity prescriptions: (i)  $\kappa=0.2 {~\rm cm^2~g^{-1}}$, (ii)  CO-rich opacity and (iii) He-rich opacity. Figure~\ref{fig:LT} shows the properties and temporal evolution of the ejecta for a constant opacity of $\kappa=0.2~{\rm cm^{2}~g^{-1}}$. The panels show the accumulated internal energy from the inner boundary to the outer boundary (top left), temperature (top right), optical depth (bottom left) and luminosity (bottom right).
		At the  initial stage, adiabatic expansion dominates the cooling of the ejecta, causing
		the total internal energy evolves as $E\propto t^{-1}$, as shown in the top-left panel.
		During this stage,  radiation dominates the specific internal energy described by
		Equations(\ref{eq:internal}) and (\ref{eq:avetem}). Consequently,  the temperature also decreases as
		$T\propto t^{-1}$.  The bottom-left panel  shows that the ejecta is initially  highly optically thick and
		gradually becomes transparent on a timescale of  $\sim 10^6$~s. As the optical depth decreases, the energy stored in the ejecta can
		escape through radiation process. In the later  stage, therefore, the cooling of the ejecta becomes more rapid, as reflected in the top-right panel.
		
		The left panel of Figure~\ref{fig:LC} shows the temporal evolution of the bolometric luminosity for
		three different opacity prescriptions. In the figure, the vertical dashed line at $t_{\rm c}\sim 2\times 10^4$~s indicates the time when the photosphere begins to recede inward through the ejecta for the case of $\kappa=0.2~{\rm cm^2~g^{-1}}$.
          For constant opacity case (dash-dotted line),
		the timescale for entire ejecta to become  transparent  is of order $\sim 10^6$~s, as discussed in the previous paragraph. Consequently,  after $t_{\rm c}\sim 2\times 10^4{~\rm s}$, the photosphere gradually recedes inward, allowing the remaining internal energy of the ejecta to be released through radiation over a timescale of  $\sim 10^6$~s.

		The left panel of Figure~\ref{fig:LC} also shows that, with a more appropriate treatment of the opacity
		for the He-rich (dotted line) and CO-rich (solid line) ejecta, the transparency timescale is of order $\sim 7\times 10^4$~s, substantially  shorter than that for the constant opacity case (dash-dotted line).
		This is because that as the ejecta cools, its opacity decreases rapidly as Figure~\ref{fig:opacity}
		shows. This allows a larger fraction of the internal energy to escape as radiation and thereby accelerating
		the cooling of the ejecta. Consequently, the bolometric luminosity shows a slight increase before exhausting
		most of the stored  internal energy, as the left panel
                of  Figure~\ref{fig:LC} shows. As seen in the figure,  although the He-rich model
		becomes transparent earlier than  the CO-rich model, reflecting  differences in the  low temperature
		opacity evolution, the overall temporal evolution of the bolometric luminosity is relatively insensitive to the composition of the ejecta.

		\subsection{Emission with shock heating}
		\label{sec:shock_result}
		\subsubsection{Dynamics of shock interaction}
		\label{sec:dyns}
		
\begin{figure*}[ht!]
			\plotone{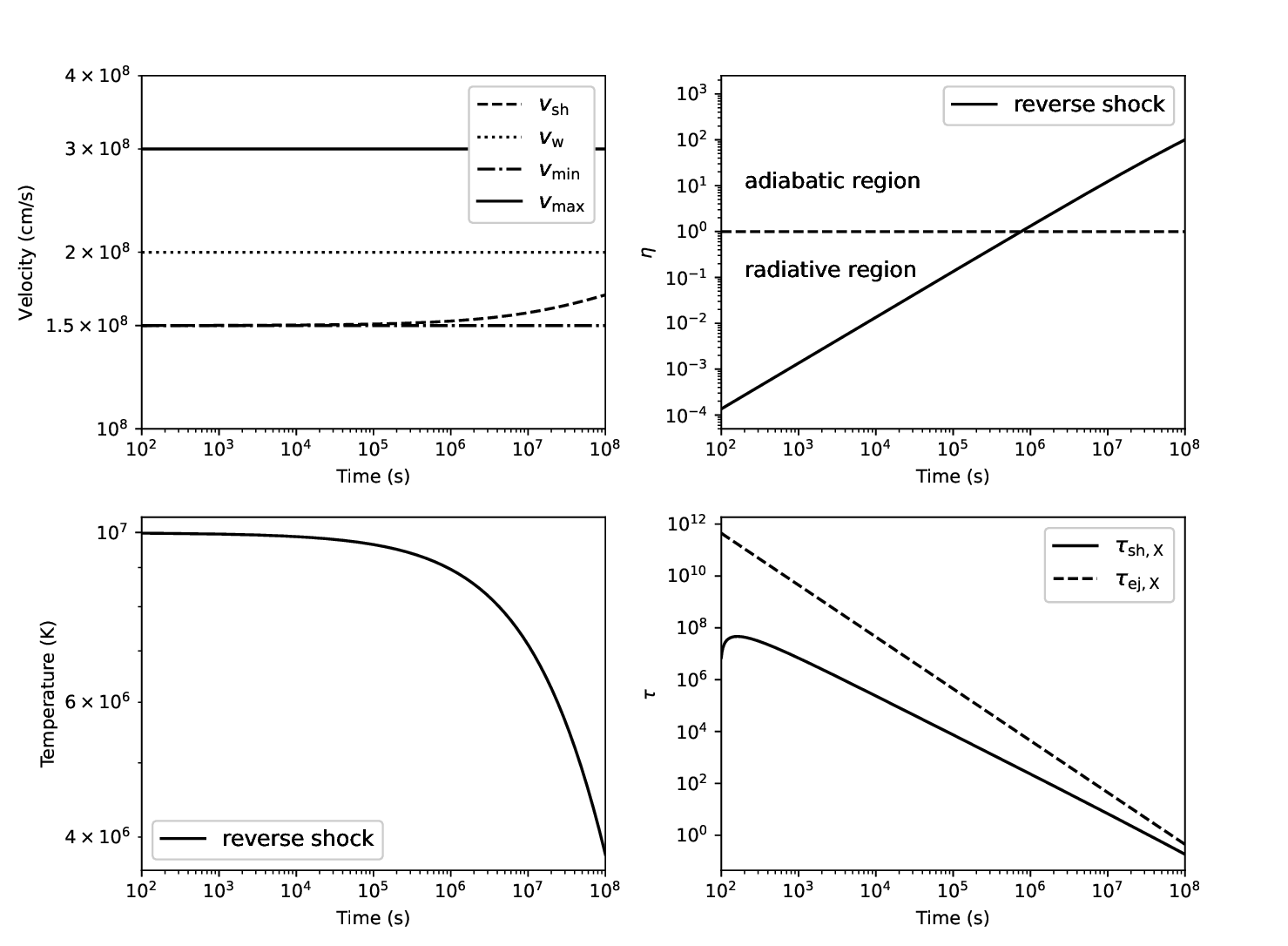}
			\caption{\emph{top left}: Evolution of the velocities for wind (dotted line), shocked shell (dashed line) and the inner (dash-dotted line) and outer (solid line) boundaries of the ejecta. \emph{top right}: Evolution of the reverse shock cooling parameter $\eta=t_{\rm c}/t_{\rm dyn}$. \emph{bottom left}: Evolution of the reverse shock temperature. \emph{bottom right}:  Evolution of the X-ray optical depths for shocked matter (solid line) and ejecta (dashed line). The parameters of ejecta and MHD wind are same
                          as Figure~\ref{fig:LC}.}
			\label{fig:dynamic}
		\end{figure*}

		As mentioned  in Section~\ref{sec:shock}, we assume that the  merger remnant launches an 
		MHD wind that interacts with the ejecta and that  at initial time of $t_0=100{~\rm s}$,
		the MHD wind catches up with the inner boundary of ejecta and creates a shock. Figure~\ref{fig:dynamic} summarizes the temporal evolution of the shock
                characteristics; the shock velocity (top left  ), cooling parameter $\eta=t_{\rm c}/t_{\rm dyn}$ (top right), shock temperature (bottom left) and X-ray optical
                depth (bottom right).  As discussed in Section~\ref{sec:dynshock}, during the  early
		evolution,  the kinetic energy density of the ejecta is significantly larger than
		that of the wind. Consequently shock velocity remains almost
		identical to the velocity  of the inner boundary of the ejecta, as shown in the top left panel. 
		As the system evolves, however, the mass density of the wind at the interaction region decreases
		as $\rho_{\rm w}\propto t^{-2}$, whereas the density of the ejecta decreases
		as $\rho_{\rm ej}\propto t^{-3}$ (Equation~(\ref{eq:rho})). Consequently, at
		$t\sim 10^5$~s, the interaction region begins to shift outward from the inner boundary. 
		
		As noted in Section~\ref{sec:shock}, in the current model, the  reverse shock located
		in the MHD wind is the dominant heating source. As the bottom left panel of  Figure~\ref{fig:dynamic} shows, the temperature of the shocked plasma
		remains of order $10^{6-7}{~\rm K}$ over the evolution time considered  in this study, and it is expressed by 
		\begin{equation}
			T_{\rm r}=\frac{3\mu m_{\rm \mu}}{16k_{\rm B}}(v_{\rm w}-v_{\rm r})^2
			\sim 2\times 10^7\mu\left[\frac{v_{\rm w}-v_{\rm r}}{10^{8}~{\rm cm~s^{-1}}}\right]^2{~\rm K}.
		\end{equation}
		Such high temperature  corresponds to soft X-ray emission from thermal bremsstrahlung process.
		The bottom right panel summarizes the optical depths of the X-ray emission by the ejecta (dashed line) and
		shocked matter (solid line), where we assume a constant opacity of $\kappa_{\rm X}=10^3 {~\rm cm^2~g^{-1}}$ (Section~\ref{sec:opacity}). The figure shows that the ejecta and the shocked matter
		remain highly opaque on a timescale of $\sim 10^8$~s. Since most emission is absorbed near the interaction region and the ejecta mass is more concentrated near the inner boundary, we assume that all shock emission is absorbed at the inner boundary of the ejecta.
		
		%Consequently we assume that 
		
		%        As shown in the left panel of Figure~\ref{fig:shock_T}, the reverse shock temperature remains of order of $10^{6-7}{\rm K}$ during evolution time. Which most part of  emission from thermal bremsstrahlung process falls in the soft X-ray band.  The X-ray emission from reverse shock are absorbed by both the shell of shocked matter and unshocked ejecta. The right panel of Figure~\ref{fig:shock_T} shows evolution of $\tau_{\rm sh,X}$, $\tau_{\rm ej,X}$ and $\tau_{\rm tot,X}$ for CO-rich composition. While we assume $\kappa_{\rm X}=10^3 {\rm cm^2~g^{-1}}$ as a constant, it may be a little over estimate of optical depth for X-ray. At early time $\tau_{\rm tot,X}\gg 1$, therefore most X-ray emission from reverse shock is absorbed and thermalized by material. As ejecta expands, density decreases and $\tau_{\rm tot,X}$ declines. After ejecta becomes totally optical thin, the reverse shock energy thermalized by the shell of shocked matter can escape from ejecta directly and be observed as optical band/IR emission. When $\tau_{\rm tot,X}$ falls below unity, the escaped X-ray of $L_{\rm esc}= {\rm exp}(-\tau_{\rm ej,X})L_{\rm r}$ becomes important.

		\subsubsection{Light curve in multi-wavelength bands}
		\label{3.2.2}
		The right panel of Figure~\ref{fig:LC} presents the bolometric luminosity evolution of the CO-rich ejecta case across multi-wavelength bands. As indicated by the dashed line,  the heating rate due to
		the shock is of the order of $10^{36}~{\rm erg~s^{-1}}$, which is significantly lower than the luminosity emitted by the ejecta.  Therefore, the shock heating has only a minor effect on the overall emission from the ejecta. Once the photosphere reaches the inner boundary of the ejecta at $t\ge 10^5$~s, the energy deposited by the shock begins to contribute to the observable emission. However,
		the  ejecta remains optically thick to X-ray at the stage  $t<5\times 10^7$~s~(the bottom right panel of Figure~\ref{fig:dynamic}), and the X-ray emission generated by reverse  shock may be  absorbed and reprocessed by the ejecta and shocked matter.  The  effective temperature of the reprocessed emission is determined by   $T_{\rm sh,eff}\sim [H_{\rm inj}/(4\pi R_{\rm sh}^2 \sigma_{\rm SB})]^{1/4}$, and the emission predominantly emerges in the FIR bands, as shown by  the dash-dotted line in the figure. The X-ray emission (solid line in the figure) directly emerges once  the optical depth drops below unity at $t\sim 10^8~{\rm s}$.
		
                After the ejecta becomes optically thin, the shock emission decreases approximately as $t^{-1}$, as
                the right panel of Figure~\ref{fig:LC} indicates. This is because, for a steady wind with approximately constant shock velocity, $t_{\rm cool}\propto t^2$ while $t_{\rm dyn}\propto t$, and the cooling parameter $\eta=t_{\rm c}/t_{\rm dyn}\propto t$. As the ejecta expands, the reverse shock evolves from radiative to adiabatic, as shown in the top right panel of Figure~\ref{fig:dynamic}. In the adiabatic limit, therefore, the radiation luminosity from reverse shock is  $L_{\rm r}\simeq 2\dot{E}_{\rm r}/(5\eta)\propto t^{-1}$.

%                For a steady wind, $\rho_{\rm w}\propto R_{\rm sh}^{-2}\propto t^{-2}$. As the relative shock velocity remains nearly constant, the shock temperature as well as the intrinsic shock power $\dot{E}_{\rm r}$ is approximately time-independent. The free-free cooling timescale gives $t_{\rm c}\propto n^{-1}\propto t^2$ because $u\propto nT$, whereas the dynamical timescale gives $t_{\rm dyn}\propto t$. Therefore, the cooling efficiency $\eta_{\rm r}=t_{\rm c}/t_{\rm dyn}\propto t$. In adiabatic regime, from Equation~\ref{L_r} we can obtain that $L_{\rm r}\simeq 2\dot{E}_{\rm r}/(5\eta_{\rm r})\propto t^{-1}$.
		
		\subsection{Dependency on  model parameters}
		\label{sec:depend}
		
\begin{figure*}[ht!]
			\plotone{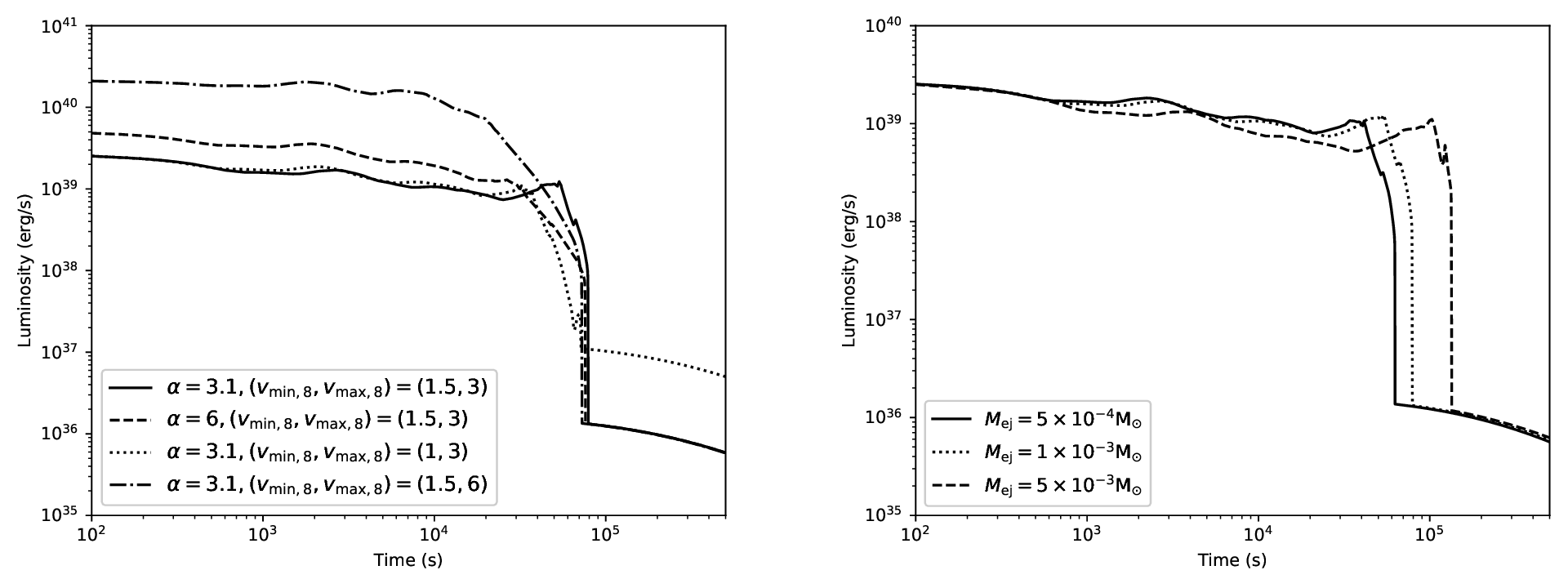}
			\caption{ The dependence of bolometric luminosity evolution on the mass-profile index $\alpha$,
				the ejecta velocities ($v_{\rm min}, v_{\rm max})$ and total ejecta mass $M_{\rm ej}$ for CO-rich model with shock heating.
				\emph{Left}: Model light curves for different index $\alpha$ and velocities, where $v_{\rm min,8}$ and
				$v_{\rm max,8}$ are the velocities of the inner and outer boundaries, respectively, in units of $10^{8}~{\rm cm~s^{-1}}$. The ejected
				mass is $M_{\rm ej}=1\times 10^{-3}M_{\odot}$. \emph{Right}: Model light curves for $M_{\rm ej}=5\times 10^{-4}$ (solid line), $1\times 10^{-3}$ (dotted line) and $5\times 10^{-3}M_{\odot}$ (dashed line), with fixed index $\alpha=3.1$ and ejecta velocities of $(v_{\rm min},v_{\rm max})=(1.5, 3)\times 10^8{~\rm cm~s^{-1}}$. The parameters of the MHD wind is $v_{\rm w}=2\times 10^8~{\rm cm~s^{-1}}$ and $\dot{M}_{\rm w}=10^{22}~{\rm g~s^{-1}}$. }
			\label{fig:alpha}
		\end{figure*}

		Figure~\ref{fig:alpha} summarizes the dependence of bolometric luminosity evolution on the power-law index ($\alpha$) of the mass distribution (equation~(\ref{eq:dm})), the velocity of homologous expansion and the total ejecta mass, assuming  CO-rich opacity.
		The solid and dashed lines show the light curves for $\alpha=3.1$ and 6,
		with the same velocity range of $(v_{\rm min,8},v_{\rm max,8})=(1.5,3)$ in units of $10^8~{\rm cm~s^{-1}}$.
		The figure illustrates  that a larger $\alpha$ results in a higher initial luminosity and an earlier recession of the photosphere.
		This behavior arises because, for larger $\alpha$, a greater fraction of the ejecta  mass is concentrated in the inner region, leaving a smaller density and, consequently, a lower opacity at the outer region. As a result, radiation can escape more efficiently
		from the ejecta, leading to a higher luminosity. Because the opacity at the outer region is smaller for a larger $\alpha$,
		the recession of the photosphere begins in earlier epoch. Within the framework of the  homologous expansion model,
		the total initial internal energy is relatively  insensitive to  the index $\alpha$. Consequently,
		the total radiation energy also depends weakly on $\alpha$,  as the figure indicates. 
		
		The solid and dotted lines present  the  light curves for minimum velocities
		$v_{\rm min,8}=1.5$ and $1$, respectively, with 
		$v_{\rm max,8}=3$. The  figure shows that (i) the total radiated energy is smaller with a smaller $v_{\rm min}$ and (ii) the initial luminosity  weakly depends on the $v_{\rm min}$.  For the adopted mass distribution with $\alpha=3.1$,
		a larger fraction of the  total initial internal energy of the ejecta is concentrated in the inner region, where the ejecta velocity
		is $v_{\rm e}\sim v_{\rm min}$. Since we assume  that the local specific internal energy density is equal to $v_{\rm e}^2/2$,
		where $v_{\rm e}$ is the local velocity, the total internal energy integrated over the ejecta mass becomes  smaller for smaller $v_{\rm min}$. This results in a smaller total  radiation energy. The reduction of the internal energy tends to reduce the luminosity.  On the other hand, the lower minimum velocity leads to a lower density in the outer regions for the adopted mass distribution, resulting in a smaller optical depth there. Radiation can therefore escape more efficiently from the ejecta, which tends to increase the luminosity. These two effects compensate each other, so that the luminosity during the initial phase depends only weakly on $v_{\rm min}$.
		
		The dependence on the maximum velocity is illustrated by comparing  the solid and dash-dotted lines, which correspond to
		$v_{\rm max, 8}=3$ and $6$, respectively, with $v_{\rm min,8}=1.5$. The figure shows that both total radiated energy and initial luminosity
		increase with increasing  $v_{\rm max}$. The  radiation escaping from the ejecta is determined by thermal energy and
		the optical depth at the photosphere, which is located close to the outer boundary during  the  initial phase. Around the outer boundary,
		the thermal energy associated with the diffusion  scales $\triangle r$ as
                $E\propto 4\pi r_{\rm max}^2\rho(r_{\rm max}) v_{\rm max}^2\triangle r\propto \rho(r_{\rm max})v_{\rm max}^4 \triangle r$. On the other hand, the diffusion timescale is  $t_{\rm diff}\sim \tau \triangle r/c$, with the optical depth scaled as  $\tau\sim \rho(r_{\rm max})r_{\rm max}\kappa\propto \rho(r_{\rm max})v_{\rm max}$. 
		Consequently, the initial luminosity scales  as $L\sim E/t_{\rm diff}\propto v_{\rm max}^3$.
		Thus, for  a  fixed  total mass of the ejecta, the calculated light
		curves are more sensitive to the maximum velocity than to the other parameters.

                After the ejecta becomes optically thin ($t>10^5$~s), the shock emission is mainly influenced by the velocity of the inner boundary of the ejecta,  for
                fixed  wind parameters ($v_{\rm w}=2\times 10^{8}~{\rm cm~s^{-1}}$ and $\dot{M}_{\rm w}=10^{22}~{\rm g~s^{-1}}$), as illustrated in Figure~\ref{fig:alpha}. This is
                because the wind  interacts with the inner boundary of the ejecta and the shock power is scaled as  $\dot{E}_{\rm r} \propto \dot{M}_{\rm w}(v_{\rm w}-v_{\rm min})^3/v_{\rm w}$. For the fixed $v_{\rm w}$, therefore, the shock power increases for
                smaller $v_{\rm min}$. The scaling law also expects that the predicted
                shock emission is proportional to the wind mass loss rate $\dot{M}_{\rm w}$ as well as $v^2_{\rm w}$.

The right panel of Figure~\ref{fig:alpha} illustrates the dependence of the light curve on the ejected mass for  $M_{\rm ej}=5\times 10^{-4} M_{\odot}$ (solid line), $1\times 10^{-3}M_{\odot}$ (dotted line) and $5\times 10^{-3}M_{\odot}$ (dashed line). As the figure shows, the bolometric luminosity at the initial stage weakly depends on the ejected mass. This is because increasing the ejecta mass tends to increase the internal energy and hence the luminosity, while it also increases in the mass density and therefore the optical depth. The latter  tends to reduce the luminosity. Consequently, these two effects compensate each other. Comparing light curves of $M_{\rm ej}=5\times 10^{-3} M_{\odot}$ and $5\times 10^{-4} M_{\odot}$, although the total mass and hence the internal energy increase by a factor of 10,
		the transparent time increases by only around a factor of 3. This is because the optical depth scales as
		$\tau\sim r\rho \kappa$, where $r\propto t$ and $\rho\propto M_{\rm ej}/r^3$. Hence the transparent time when $\tau\sim 1$  scales
		as $t\propto M_{\rm ej}^{1/2}$, explaining the light curve behaviors
                The figure also demonstrates  that  the radiation from the shock depends only weakly on the parameters.  		
		
		\section{Discussion}
		\label{sec:4}
		\subsection{Observational prospects}   
		
		In this study, we investigated the emission from the ejecta produced by the non-explosive DWD merger process.
		Our model with shock heating predicts two distinct observational phases.  During the early phase,  the observed radiation is  dominated by thermal emission from optically thick ejecta and its bolometric luminosity is of order $10^{39}~{\rm erg~s^{-1}}$. The soft X-ray from thermal emission of photosphere appears briefly at initial and then disappears. As the ejecta cools,  its emission gradually shifts toward longer wavelengths, as shown in the right panel of
		Figure~\ref{fig:LC}.  Once the photosphere of the ejecta reaches the inner boundary, the reprocessed emission from the shock begins to emerge in the IR bands.  The soft X-ray emission from the shock eventually emerges after $t\sim 10^8$~s.
		
		The transient emissions discussed in the current study have not been firmly confirmed by  current multi-wavelength observations.
		This would be because the predicted peak luminosity in the optical bands ($L\sim 10^{39}~{\rm erg~s^{-1}}$) is four to five orders of magnitude fainter than that  of the typical  supernovae ($L\sim 10^{43}~{\rm erg~s^{-1}}$) and/or other bright transient process. On the other hand,
		although the peak luminosity  is higher than  that of the nova ($\sim 10^{38}~{\rm erg~s^{-1}}$),  the event rate is expected to be substantially lower. Therefore, dedicated and more sensitive multi-wavelength observations will be required to identify and confirm this type of transient emission.
		
		\begin{figure*}[ht!]
			\plotone{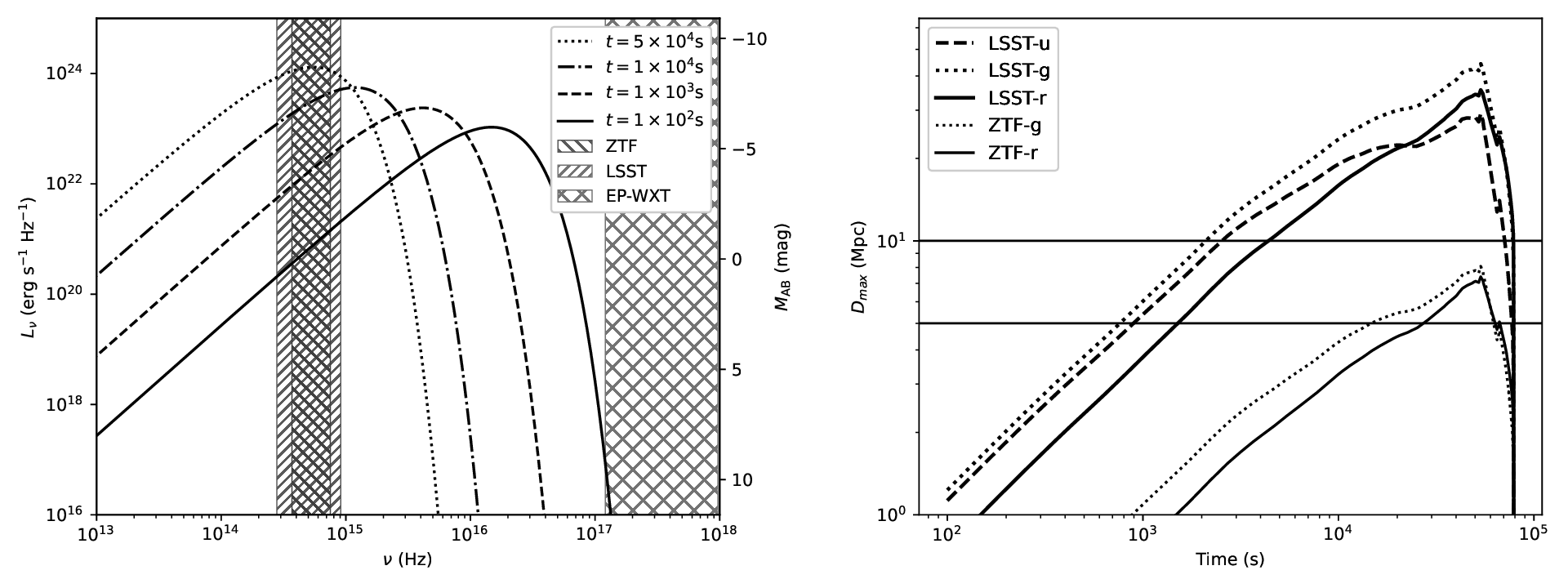}
			\caption{\emph{Left}: Spectra and magnitude  of CO-rich ejecta  at the moment of $t=1\times 10^2{~\rm s}$ (solid line), $t=1\times 10^3 {~\rm s}$ (dashed line), $t=1\times 10^4{~\rm s}$ (dash-dotted line) and $t=5\times 10^4 {~\rm s}$ (dotted line). The shaded areas indicate the frequency bands covered by ZTF, LSST and EP-WXT. \emph{Right}: The maximum detection distance $D_{\rm max}$ as a function of postmerger time for the LSST $u$ (thick dashed line), $g$ (dotted line) and $r$ (solid line) bands and the ZTF $g$ (thin dotted line) and $r$ (thin solid line) bands. Horizontal lines mark the 5 and 10 Mpc for reference. The parameters of the ejecta and MHD wind are same as Figure~\ref{fig:LC}.
			}
			\label{fig:spectrum}
		\end{figure*}
		
		\paragraph{Optical bands} To estimate the optical band detectability of the ejecta for ongoing projects, such as the Zwicky Transient Facility (ZTF) \citep{2019PASP..131a8002B}  and the Vera C. Rubin Observatory's Legacy Survey of Space and Time (LSST) ~\citep{2019ApJ...873..111I},
		we calculate the observed flux in frequency weighted by the filter transmission function of detector ~\citep{2012PASP..124..140B}
		\begin{equation}
			L_{\nu}(t)=\frac{\int 4\pi R_{\rm ph}^2(t)B_{\nu}(T_{\rm eff}(t))S_{\rm X} (\nu)d\nu /\nu }{\int S_{\rm X} (\nu) d\nu/\nu}
		\end{equation}
		where $S_{\rm X}{(\nu)}$ is the response function obtained from official websites of  ZTF\footnote{\url{https://github.com/MickaelRigault/ztfquery}} and LSST\footnote{\url{https://rubinobservatory.org/for-scientists/rubin-101/key-numbers}}. The  luminosity is converted into the absolute AB magnitude of
		\begin{equation}
			M_{\rm AB}(t)=-2.5{\rm log_{10}}\left(\frac{L_{\nu}(t)}{4\pi d_L^2}\right)-48.6
		\end{equation}
		where $d_{\rm L}=10$~pc. We estimate  the maximum detection distance $D_{\rm max}$ for a specific  photometric band of the  survey from
		\begin{equation}
			D_{\rm max}(t)[{\rm pc}]=10^{0.2(m_{\rm lim}-M_{\rm AB}(t)+5)}
			\label{dmax}
		\end{equation}
		where $m_{{\rm lim}}$ is the limited magnitude for the particular photometric band of a survey. 
		Figure~\ref{fig:spectrum} illustrates the detectability of the emission by ZTF and LSST. The left panel shows that the optical transient reaches the peak AB magnitude of $M_{\rm AB}\simeq -8.7$ at around $5\times 10^4~{\rm s}$ after merger. Accordingly, the right panel indicates that
		ZTF can detect  the source to a   distance  of $\sim 5-8$~Mpc at the peak brightness, while LSST can reach $\sim10-45$~Mpc,
		depending on the observation filters. 
		
We estimate  the detection rates of two surveys as follows. The ZTF Northern Sky Survey observation, using  $g$ and $r$ bands, covers  $23,675~{\rm deg^2}$ of sky within a cadence of  $t_{\rm cad}=3$ days, corresponding to a sky footprint  fraction of $f_{\rm sky}=0.57$~\citep{2019PASP..131f8003B}. On the other hand, the Wide Fast Deep (WFD) survey of LSST  covers $18,000~{\rm deg^2}$ of the sky
		within a cadence of  $t_{\rm cad}=3$ days,  using
		one of six filters(u,g,r,i,z,and y), corresponding to the sky footprint fraction of $f_{\rm sky}=0.44$~\citep{2019ApJ...873..111I}.
		We then estimate the effective survey volume
		for the current WD merger scenario as  
		\begin{equation}
			V_{\rm eff}=f_{\rm sky}\frac{4\pi\int_{t_0} ^{t_{\rm cad}} D_{\rm max}^3(t)dt}{3t_{\rm cad}}.
			\label{volume}
		\end{equation}
		The detection can be estimated by multiplying the effective survey volume by event rate.  For example, it has been estimated that DWD merger rate within a Hubble time is
                $R_{\rm DWD}\approx (5-7)\times 10^5~{\rm Gpc^{-3} yr^{-1}}$ and $15\%$ of DWD mergers produce SNe Ia~\citep{2018MNRAS.476.2584M}.
                Assuming most of the remaining 85\% of merger products are stable WDs,  we  estimate that for observations with $g$-band filter,  LSST can potentially detect events with a rate of  $\sim 10.8$ per year, while ZTF with  $\sim 0.1$ per year, adopting $R_{\rm DWD}=7\times 10^5~{\rm Gpc^{-3}yr^{-1}}$, and
                model parameters same as those in Figure~\ref{fig:LC}.

\begin{figure*}[ht!]
      	\plotone{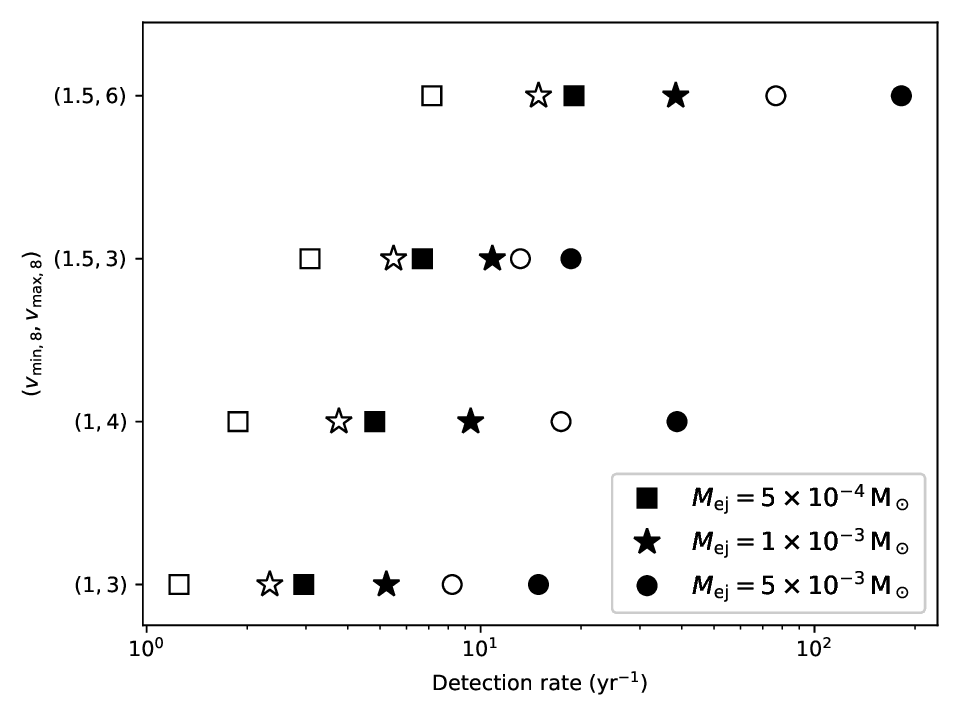}
      	\caption{Predicted detection rates for non-explosive DWD merger events using only the LSST $g$-band filter and using two different filters, for different ejecta parameter sets of the ejecta velocities $(v_{\rm min},v_{\rm max})$ and total ejecta mass $M_{\rm ej}$. ($v_{\rm min,8},v_{\rm max,8}$) are velocities of inner and outer boundaries in units of $10^8~{\rm cm~s^{-1}}$. Squares, stars and circles denote $M_{\rm ej}=5\times 10^{-4}$, $1\times 10^{-3}$ and $5\times 10^{-3} {~\rm M_{\odot}}$, respectively. Filled  symbols represent cases of using only $g$-band filter and open symbols represent using two different filters, with adopted $R_{\rm DWD}=7\times 10^5~{\rm Gpc^{-3}yr^{-1}}$ and fixed index $\alpha=3.1$.}
        \label{fig:rate}
      \end{figure*}

                LSST WFD survey  normally visits one sky direction in pairs separated by  $\delta t\sim 33$ minutes using two different filters. To estimate the detection rate
                for such survey strategy, it may be more appropriate to adopt $D_{\rm max}(t)={\rm min}[D_{\rm max,~filter~1}(t),D_{\rm max,~filter~2}(t+\delta t)]$ for the maximum detection distance
in equation~(\ref{volume}). Figure~\ref{fig:rate} compares detection rates from LSST observations with only the $g$-band filter (filled symbols) and from those with two different filters (open symbols),
for different model parameters of the ejecta velocities $(v_{\rm min},v_{\rm max})$ and total mass $M_{\rm ej}$.
For the adopted parameter sets, the detection rates range from $\sim 1$ to $\sim 180~{\rm yr^{-1}}$ and
generally increase with the total ejecta mass and the velocities. Increasing the total ejecta mass  weakly affects the initial luminosity   but significantly prolongs the transparent time of the ejecta as shown in Figure~\ref{fig:alpha}, thereby leading to a higher detection rate.  Figure also shows that for a fixed total ejecta mass, the detection rate increases with $v_{\rm max}$ and/or $v_{\rm min}$ of the ejecta. This is because  larger  $v_{\rm max}$ (or $v_{\rm min}$) increases the initial radiative luminosity, as shown in Figure~\ref{fig:alpha}, resulting in
increase of the detection rate.

		\paragraph{IR bands} As shown in the right panel of Figure~\ref{fig:LC}, our model predicts that the reprocessed shock emission emerges predominantly in the infrared bands  and
		may therefore be accessible to observations with the James Webb Space Telescope (JWST)~\citep{2018ConPh..59..251K}. With a flux detection limit $F_{\rm lim}\sim 0.1\mu {\rm Jy}$ at the wavelength of $\lambda\sim 10\mu {\rm m}$  of JWST \footnote{\url{https://jwst-docs.stsci.edu/jwst-mid-infrared-instrument/miri-performance/miri-sensitivity}}, the reprocessed shock emission could be detectable out to
		a  distance of
		$\sim 15(L/10^{36}~{\rm erg~s^{-1}})^{1/2}(\lambda/10\mu{\rm m})^{1/2}(F_{\rm lim}/0.1\mu{\rm Jy})^{-1/2}$~Mpc, although it depends on the assumed MHD wind parameters.  JWST follow-up observations of  optical transients associated with  DWD merger candidates could provide an opportunity to search for evidence of an  MHD wind from the newly born merger product.

		\paragraph{X-ray  bands} As shown in the right panel of Figure~\ref{fig:LC}, the emission from the ejecta during the initial stage~($t\sim 100$~s) is
		dominated by soft X-rays. The X-ray luminosity rapidly declines as the ejecta cools, with a dynamical timescale. This transient X-ray emission may be accessible to wide-field observations  with the Wide-field X-ray telescope (WXT) onboard the Einstein Probe (EP) \citep{2025SCPMA..6839501Y}. As shown in Figure~\ref{fig:spectrum}, however, the 0.5-4~keV band covered by EP/WXT observations lies in the Wien tail of the thermal emission from the ejecta. Consequently,  the predicted X-ray luminosity in this band is  highly sensitive to the ejecta temperature and, hence, to the model parameters.  Nevertheless, our model predicts a very soft X-ray transient from the ejecta that lasts  $\sim 10^{2}-10^{3}$~s as a potential observational signature of the early evolution of the ejecta. In addition, the current model predicts that the X-ray emission from the shock emerges
		after $t\sim 10^8$~s with a luminosity of $\sim 10^{34}~{\rm erg~s^{-1}}$, as shown in the right panel of Figure~\ref{fig:LC}.
		Given the sensitivity of current X-ray telescopes, such late-time X-ray emission would be detectable only if the merger occurs within the Galaxy.

		\subsection{Comparison with previous works}
			Several previous studies have discussed the emission from the ejecta of DWD mergers~\citep[e.g.][]{2019JCAP...03..044R,2023ApJ...958..134S,2026JHEAp..5300600R}. First, we calculate the local opacity $\kappa_{\rm R}(T,\rho)$ using publicly available tables, whereas previous studies adopt a constant opacity. As shown in the left panel of Figure~\ref{fig:LC}, the early bolometric luminosities calculated without shock heating are of the same order, but the ejecta becomes transparent 1-2 orders of magnitude  earlier with the tabulated opacity. Therefore, we predict a more rapid decline in the emission than previous studies.
	
	Second, we consider the shock interaction between MHD wind and ejecta as the heating source of the ejecta. However, fallback accretion and magnetic dipole radiation from the central WD may coexist with the MHD wind. The numerical simulations of \cite{2014MNRAS.438...14D} suggest that the mass of bound material falling back onto the disk can exceed that of the dynamical ejecta by one order of magnitude. In the WD remnant models of~\cite{2019JCAP...03..044R} and~\cite{2023ApJ...958..134S}, fallback accretion dominates the energy injection at early times, with an initial fallback power of $\sim10^{48}~{\rm erg~s^{-1}}$ in the former and an assumed energy deposition rate of $10^{46}~{\rm erg~s^{-1}}$ in the latter. The contribution from magnetic dipole radiation is relatively smaller, with a luminosity around $10^{33}~{\rm erg~s^{-1}}$ even for a WD with a surface magnetic field of $10^9~{\rm G}$~\citep{2023ApJ...958..134S}. If a large fraction of the accretion power is deposited in the ejecta, fallback heating may exceed shock heating and dominate the early thermal emission of the ejecta, thereby enhancing the optical luminosity. The fallback accretion flow may also suppress the MHD wind where they interact. However, the fallback accretion rate decreases with time.
    The time evolution of the fallback power is commonly expressed as
		\begin{equation}
			L_{\rm fb}=\frac{L_{\rm fb,0}}{(1+t/t_{\rm fb})^{\rm n}},
		\end{equation}
		where $L_{\rm fb,0}$ is the initial fallback rate, $t_{\rm fb}$ is the typical fallback timescale and $n\sim 1.3$ ~\citep{2023ApJ...958..134S}. Hence if the kinetic luminosity
		of the MHD wind $\sim 10^{38}~{\rm erg~s^{-1}}$ could overcome the fallback rate in the later phase, the wind may eventually catch up with the expanding ejecta, yielding 
		the shock emission visible in the IR bands to X-ray bands, as discussed in section~\ref{3.2.2}.  
	
	In the NS remnant models of ~\cite{2026JHEAp..5300600R}, magnetic dipole radiation from the rapidly rotating, strongly magnetized NS provides the dominant heating source of the ejecta. 
	Most of the spin-down power is deposited in the ejecta at early times, producing a bright optical transient, whereas the deposition fraction decreases as the opacity declines due to the expansion of the ejecta. In our model, however, the WD remnant launches an MHD wind during its giant phase~\citep{2025MNRAS.539.3013C}. With the magnetic flux $\Phi_{\rm B}\sim B_{\rm d}R^2$ and adopting the angular speed of Keplerian value $\Omega_{\rm K}=\sqrt{GM_{\rm WD}/R^3}$, the magnetic dipole radiation can be estimated as $L_{\rm sd}\sim \Phi_{\rm B}^2M_{\rm WD}^2 G^2/(c^3 R^4)$. For $M_{\rm WD}=1.3M_\odot$, $R\sim 10^{10}~{\rm cm}$
	and $\Phi_{\rm B}\sim 10^{25}~{\rm G~cm^2}$ of typical strongly magnetized remnant, 
    the spin-down power is of the order of $10^{31}~{\rm erg~s^{-1}}$,  which is well below the early fallback accretion power and the shock heating. Within the framework of our model, therefore, the spin-down radiation provides a negligible contribution to the heating of the ejecta.

	Finally, for their WD fallback model discussed in Appendix B, \cite{2026JHEAp..5300600R} estimates an upper limit of $\sim3\times10^3~{\rm yr^{-1}}$ for the LSST $g$-band detection rate based on the peak magnitude, whereas the rate decreases to $150$ and $30~{\rm yr^{-1}}$ for cadences of two and three days, respectively, after the first observation at peak luminosity. In this work, we estimate the detection rate using the effective survey volume and predict the detection rate of  $\sim 1-180~{\rm yr^{-1}}$  depending on the model parameters. Hence, we conclude that within current theoretical uncertainties, the  LSST  detection rate is expected to be several to a few hundred events per year.

		\section{Summary}
		\label{sec:5}
                We have investigated  the electromagnetic emission from ejecta ($\sim 10^{-4}-10^{-3}M_{\odot}$) produced in a non-explosive DWD merger which leaves a hot, rapidly rotating and highly magnetized WD remnant. We have solved the homologous expansion and radiative transfer evolution of ejecta with temperature- and density-dependent opacity. We have proposed the shock interaction between MHD wind from central merger remnant  and the expanding ejecta, and considered the  heating of ejecta by the shock. During early phase the emission is dominated by cooling of optically thick ejecta, with a bolometric luminosity of order of $10^{39}{~\rm erg~s^{-1}}$, whereas the shock heating power is around $10^{36}{~\rm erg~s^{-1}}$. As the ejecta expands and cools, the emission shifts toward longer wavelengths. After the ejecta becomes totally transparent, the reprocessed emission from the  shock  begins to emerge in IR bands, followed by the emergence of direct soft X-ray emission~$\sim 10^{34}~{\rm erg~s^{-1}}$ from the shock at  $t\sim 10^8{~\rm s}$.
		We have discussed the transient observation about CO-rich ejecta model with shock heating in ZTF and LSST. The optical transient reaches the peak absolute AB magnitude of $M_{\rm AB}\simeq -8.7$ at around $5\times 10^4{~\rm s}$ after merger, corresponding to peak detection distances of $5-8$ Mpc for ZTF and $10-45$ Mpc for LSST within different filters. We conclude that, with the current theoretical uncertainties, the LSST  detection rate is expected to be several to a few hundred events per year. Furthermore,  our MHD wind model predicts that after the ejecta becomes transparent in the optical bands, reprocessed shock emission emerges in the IR bands, which
               could  be tested through the JWST observation.
		
    \begin{acknowledgments}
This work is supported by the
National Natural Science Foundation of China (grant No. 12573044).	       
    \end{acknowledgments}

		%% For this sample we use BibTeX plus aasjournalv7.bst to generate the
		
		\bibliography{main}{}

\begin{thebibliography}{}
\expandafter\ifx\csname natexlab\endcsname\relax\def\natexlab#1{#1}\fi
\providecommand{\url}[1]{\href{#1}{#1}}
\providecommand{\dodoi}[1]{doi:~\href{http://doi.org/#1}{\nolinkurl{#1}}}
\providecommand{\doeprint}[1]{\href{http://ascl.net/#1}{\nolinkurl{http://ascl.net/#1}}}
\providecommand{\doarXiv}[1]{\href{https://arxiv.org/abs/#1}{\nolinkurl{https://arxiv.org/abs/#1}}}

% type= article
\bibitem[{L. {Becerra} {et~al.}(2018){Becerra}, {Rueda}, {Lor{\'e}n-Aguilar},
  \& {Garc{\'\i}a-Berro}}]{2018ApJ...857..134B}
{Becerra}, L., {Rueda}, J.~A., {Lor{\'e}n-Aguilar}, P., \& {Garc{\'\i}a-Berro},
  E. 2018, \bibinfo{title}{{The Spin Evolution of Fast-rotating, Magnetized
  Super-Chandrasekhar White Dwarfs in the Aftermath of White Dwarf Mergers},}
  \apj, 857, 134, \dodoi{10.3847/1538-4357/aabc12}

% type= article
\bibitem[{E.~C. {Bellm} {et~al.}(2019{\natexlab{a}}){Bellm}, {Kulkarni},
  {Graham}, {Dekany}, {Smith}, {Riddle}, {Masci}, {Helou}, {Prince}, {Adams},
  {Barbarino}, {Barlow}, {Bauer}, {Beck}, {Belicki}, {Biswas}, {Blagorodnova},
  {Bodewits}, {Bolin}, {Brinnel}, {Brooke}, {Bue}, {Bulla}, {Burruss}, {Cenko},
  {Chang}, {Connolly}, {Coughlin}, {Cromer}, {Cunningham}, {De}, {Delacroix},
  {Desai}, {Duev}, {Eadie}, {Farnham}, {Feeney}, {Feindt}, {Flynn},
  {Franckowiak}, {Frederick}, {Fremling}, {Gal-Yam}, {Gezari}, {Giomi},
  {Goldstein}, {Golkhou}, {Goobar}, {Groom}, {Hacopians}, {Hale}, {Henning},
  {Ho}, {Hover}, {Howell}, {Hung}, {Huppenkothen}, {Imel}, {Ip}, {Ivezi{\'c}},
  {Jackson}, {Jones}, {Juric}, {Kasliwal}, {Kaspi}, {Kaye}, {Kelley},
  {Kowalski}, {Kramer}, {Kupfer}, {Landry}, {Laher}, {Lee}, {Lin}, {Lin},
  {Lunnan}, {Giomi}, {Mahabal}, {Mao}, {Miller}, {Monkewitz}, {Murphy},
  {Ngeow}, {Nordin}, {Nugent}, {Ofek}, {Patterson}, {Penprase}, {Porter},
  {Rauch}, {Rebbapragada}, {Reiley}, {Rigault}, {Rodriguez}, {van Roestel},
  {Rusholme}, {van Santen}, {Schulze}, {Shupe}, {Singer}, {Soumagnac}, {Stein},
  {Surace}, {Sollerman}, {Szkody}, {Taddia}, {Terek}, {Van Sistine}, {van
  Velzen}, {Vestrand}, {Walters}, {Ward}, {Ye}, {Yu}, {Yan}, \&
  {Zolkower}}]{2019PASP..131a8002B}
{Bellm}, E.~C., {Kulkarni}, S.~R., {Graham}, M.~J., {et~al.}
  2019{\natexlab{a}}, \bibinfo{title}{{The Zwicky Transient Facility: System
  Overview, Performance, and First Results},} \pasp, 131, 018002,
  \dodoi{10.1088/1538-3873/aaecbe}

% type= article
\bibitem[{E.~C. {Bellm} {et~al.}(2019{\natexlab{b}}){Bellm}, {Kulkarni},
  {Barlow}, {Feindt}, {Graham}, {Goobar}, {Kupfer}, {Ngeow}, {Nugent}, {Ofek},
  {Prince}, {Riddle}, {Walters}, \& {Ye}}]{2019PASP..131f8003B}
{Bellm}, E.~C., {Kulkarni}, S.~R., {Barlow}, T., {et~al.} 2019{\natexlab{b}},
  \bibinfo{title}{{The Zwicky Transient Facility: Surveys and Scheduler},}
  \pasp, 131, 068003, \dodoi{10.1088/1538-3873/ab0c2a}

% type= article
\bibitem[{A.~M. {Beloborodov}(2014){Beloborodov}}]{2014MNRAS.438..169B}
{Beloborodov}, A.~M. 2014, \bibinfo{title}{{Magnetically powered outbursts from
  white dwarf mergers},} \mnras, 438, 169, \dodoi{10.1093/mnras/stt2140}

% type= article
\bibitem[{W. {Benz} {et~al.}(1990){Benz}, {Bowers}, {Cameron}, \&
  {Press}}]{1990ApJ...348..647B}
{Benz}, W., {Bowers}, R.~L., {Cameron}, A.~G.~W., \& {Press}, W.~H. 1990,
  \bibinfo{title}{{Dynamic Mass Exchange in Doubly Degenerate Binaries. I. 0.9
  and 1.2 M$_{sun}$ Stars},} \apj, 348, 647, \dodoi{10.1086/168273}

% type= article
\bibitem[{M.~C. {Bersten} {et~al.}(2011){Bersten}, {Benvenuto}, \&
  {Hamuy}}]{2011ApJ...729...61B}
{Bersten}, M.~C., {Benvenuto}, O., \& {Hamuy}, M. 2011,
  \bibinfo{title}{{Hydrodynamical Models of Type II Plateau Supernovae},} \apj,
  729, 61, \dodoi{10.1088/0004-637X/729/1/61}

% type= article
\bibitem[{M. {Bessell} \& S. {Murphy}(2012){Bessell} \&
  {Murphy}}]{2012PASP..124..140B}
{Bessell}, M., \& {Murphy}, S. 2012, \bibinfo{title}{{Spectrophotometric
  Libraries, Revised Photonic Passbands, and Zero Points for UBVRI, Hipparcos,
  and Tycho Photometry},} \pasp, 124, 140, \dodoi{10.1086/664083}

% type= article
\bibitem[{I. {Caiazzo} {et~al.}(2021){Caiazzo}, {Burdge}, {Fuller}, {Heyl},
  {Kulkarni}, {Prince}, {Richer}, {Schwab}, {Andreoni}, {Bellm}, {Drake},
  {Duev}, {Graham}, {Helou}, {Mahabal}, {Masci}, {Smith}, \&
  {Soumagnac}}]{2021Natur.595...39C}
{Caiazzo}, I., {Burdge}, K.~B., {Fuller}, J., {et~al.} 2021, \bibinfo{title}{{A
  highly magnetized and rapidly rotating white dwarf as small as the Moon},}
  \nat, 595, 39, \dodoi{10.1038/s41586-021-03615-y}

% type= article
\bibitem[{Y. {Cheng} \& J. {Takata}(2025){Cheng} \&
  {Takata}}]{2025MNRAS.539.3013C}
{Cheng}, Y., \& {Takata}, J. 2025, \bibinfo{title}{{Spin evolution modelling
  for a newly formed white dwarf resulting from binary white dwarf merger},}
  \mnras, 539, 3013, \dodoi{10.1093/mnras/staf580}

% type= article
\bibitem[{R.~A. {Chevalier}(1982){Chevalier}}]{1982ApJ...258..790C}
{Chevalier}, R.~A. 1982, \bibinfo{title}{{Self-similar solutions for the
  interaction of stellar ejecta with an external medium.},} \apj, 258, 790,
  \dodoi{10.1086/160126}

% type= article
\bibitem[{M. {Dan} {et~al.}(2014){Dan}, {Rosswog}, {Br{\"u}ggen}, \&
  {Podsiadlowski}}]{2014MNRAS.438...14D}
{Dan}, M., {Rosswog}, S., {Br{\"u}ggen}, M., \& {Podsiadlowski}, P. 2014,
  \bibinfo{title}{{The structure and fate of white dwarf merger remnants},}
  \mnras, 438, 14, \dodoi{10.1093/mnras/stt1766}

% type= article
\bibitem[{E. {Garc{\'\i}a-Berro} {et~al.}(2012){Garc{\'\i}a-Berro},
  {Lor{\'e}n-Aguilar}, {Aznar-Sigu{\'a}n}, {Torres}, {Camacho}, {Althaus},
  {C{\'o}rsico}, {K{\"u}lebi}, \& {Isern}}]{2012ApJ...749...25G}
{Garc{\'\i}a-Berro}, E., {Lor{\'e}n-Aguilar}, P., {Aznar-Sigu{\'a}n}, G.,
  {et~al.} 2012, \bibinfo{title}{{Double Degenerate Mergers as Progenitors of
  High-field Magnetic White Dwarfs},} \apj, 749, 25,
  \dodoi{10.1088/0004-637X/749/1/25}

% type= article
\bibitem[{J. {Guerrero} {et~al.}(2004){Guerrero}, {Garc{\'\i}a-Berro}, \&
  {Isern}}]{2004A&A...413..257G}
{Guerrero}, J., {Garc{\'\i}a-Berro}, E., \& {Isern}, J. 2004,
  \bibinfo{title}{{Smoothed Particle Hydrodynamics simulations of merging white
  dwarfs},} \aap, 413, 257, \dodoi{10.1051/0004-6361:20031504}

% type= article
\bibitem[{V.~V. {Gvaramadze} {et~al.}(2019){Gvaramadze}, {Gr{\"a}fener},
  {Langer}, {Maryeva}, {Kniazev}, {Moskvitin}, \&
  {Spiridonova}}]{2019Natur.569..684G}
{Gvaramadze}, V.~V., {Gr{\"a}fener}, G., {Langer}, N., {et~al.} 2019,
  \bibinfo{title}{{A massive white-dwarf merger product before final
  collapse},} \nat, 569, 684, \dodoi{10.1038/s41586-019-1216-1}

% type= article
\bibitem[{M.~S. {Hernandez} {et~al.}(2024){Hernandez}, {Schreiber},
  {Landstreet}, {Bagnulo}, {Parsons}, {Chavarria}, {Toloza}, \&
  {Bell}}]{2024MNRAS.528.6056H}
{Hernandez}, M.~S., {Schreiber}, M.~R., {Landstreet}, J.~D., {et~al.} 2024,
  \bibinfo{title}{{Rotation plays a role in the generation of magnetic fields
  in single white dwarfs},} \mnras, 528, 6056, \dodoi{10.1093/mnras/stae307}

% type= article
\bibitem[{{\v{Z}}. {Ivezi{\'c}} {et~al.}(2019){Ivezi{\'c}}, {Kahn}, {Tyson},
  {Abel}, {Acosta}, {Allsman}, {Alonso}, {AlSayyad}, {Anderson}, {Andrew},
  {Angel}, {Angeli}, {Ansari}, {Antilogus}, {Araujo}, {Armstrong}, {Arndt},
  {Astier}, {Aubourg}, {Auza}, {Axelrod}, {Bard}, {Barr}, {Barrau}, {Bartlett},
  {Bauer}, {Bauman}, {Baumont}, {Bechtol}, {Bechtol}, {Becker}, {Becla},
  {Beldica}, {Bellavia}, {Bianco}, {Biswas}, {Blanc}, {Blazek}, {Blandford},
  {Bloom}, {Bogart}, {Bond}, {Booth}, {Borgland}, {Borne}, {Bosch}, {Boutigny},
  {Brackett}, {Bradshaw}, {Brandt}, {Brown}, {Bullock}, {Burchat}, {Burke},
  {Cagnoli}, {Calabrese}, {Callahan}, {Callen}, {Carlin}, {Carlson},
  {Chandrasekharan}, {Charles-Emerson}, {Chesley}, {Cheu}, {Chiang}, {Chiang},
  {Chirino}, {Chow}, {Ciardi}, {Claver}, {Cohen-Tanugi}, {Cockrum}, {Coles},
  {Connolly}, {Cook}, {Cooray}, {Covey}, {Cribbs}, {Cui}, {Cutri}, {Daly},
  {Daniel}, {Daruich}, {Daubard}, {Daues}, {Dawson}, {Delgado}, {Dellapenna},
  {de Peyster}, {de Val-Borro}, {Digel}, {Doherty}, {Dubois},
  {Dubois-Felsmann}, {Durech}, {Economou}, {Eifler}, {Eracleous}, {Emmons},
  {Fausti Neto}, {Ferguson}, {Figueroa}, {Fisher-Levine}, {Focke}, {Foss},
  {Frank}, {Freemon}, {Gangler}, {Gawiser}, {Geary}, {Gee}, {Geha}, {Gessner},
  {Gibson}, {Gilmore}, {Glanzman}, {Glick}, {Goldina}, {Goldstein}, {Goodenow},
  {Graham}, {Gressler}, {Gris}, {Guy}, {Guyonnet}, {Haller}, {Harris},
  {Hascall}, {Haupt}, {Hernandez}, {Herrmann}, {Hileman}, {Hoblitt}, {Hodgson},
  {Hogan}, {Howard}, {Huang}, {Huffer}, {Ingraham}, {Innes}, {Jacoby}, {Jain},
  {Jammes}, {Jee}, {Jenness}, {Jernigan}, {Jevremovi{\'c}}, {Johns}, {Johnson},
  {Johnson}, {Jones}, {Juramy-Gilles}, {Juri{\'c}}, {Kalirai}, {Kallivayalil},
  {Kalmbach}, {Kantor}, {Karst}, {Kasliwal}, {Kelly}, {Kessler}, {Kinnison},
  {Kirkby}, {Knox}, {Kotov}, {Krabbendam}, {Krughoff}, {Kub{\'a}nek},
  {Kuczewski}, {Kulkarni}, {Ku}, {Kurita}, {Lage}, {Lambert}, {Lange},
  {Langton}, {Le Guillou}, {Levine}, {Liang}, {Lim}, {Lintott}, {Long},
  {Lopez}, {Lotz}, {Lupton}, {Lust}, {MacArthur}, {Mahabal}, {Mandelbaum},
  {Markiewicz}, {Marsh}, {Marshall}, {Marshall}, {May}, {McKercher}, {McQueen},
  {Meyers}, {Migliore}, {Miller}, \& {Mills}}]{2019ApJ...873..111I}
{Ivezi{\'c}}, {\v{Z}}., {Kahn}, S.~M., {Tyson}, J.~A., {et~al.} 2019,
  \bibinfo{title}{{LSST: From Science Drivers to Reference Design and
  Anticipated Data Products},} \apj, 873, 111, \dodoi{10.3847/1538-4357/ab042c}

% type= article
\bibitem[{S. {Ji} {et~al.}(2013){Ji}, {Fisher}, {Garc{\'\i}a-Berro},
  {Tzeferacos}, {Jordan}, {Lee}, {Lor{\'e}n-Aguilar}, {Cremer}, \&
  {Behrends}}]{2013ApJ...773..136J}
{Ji}, S., {Fisher}, R.~T., {Garc{\'\i}a-Berro}, E., {et~al.} 2013,
  \bibinfo{title}{{The Post-merger Magnetized Evolution of White Dwarf
  Binaries: The Double-degenerate Channel of Sub-Chandrasekhar Type Ia
  Supernovae and the Formation of Magnetized White Dwarfs},} \apj, 773, 136,
  \dodoi{10.1088/0004-637X/773/2/136}

% type= article
\bibitem[{J. {Kalirai}(2018){Kalirai}}]{2018ConPh..59..251K}
{Kalirai}, J. 2018, \bibinfo{title}{{Scientific discovery with the James Webb
  Space Telescope},} Contemporary Physics, 59, 251,
  \dodoi{10.1080/00107514.2018.1467648}

% type= article
\bibitem[{D. {Kasen} {et~al.}(2017){Kasen}, {Metzger}, {Barnes}, {Quataert}, \&
  {Ramirez-Ruiz}}]{2017Natur.551...80K}
{Kasen}, D., {Metzger}, B., {Barnes}, J., {Quataert}, E., \& {Ramirez-Ruiz}, E.
  2017, \bibinfo{title}{{Origin of the heavy elements in binary neutron-star
  mergers from a gravitational-wave event},} \nat, 551, 80,
  \dodoi{10.1038/nature24453}

% type= article
\bibitem[{K. {Kashiyama} {et~al.}(2019){Kashiyama}, {Fujisawa}, \&
  {Shigeyama}}]{2019ApJ...887...39K}
{Kashiyama}, K., {Fujisawa}, K., \& {Shigeyama}, T. 2019, \bibinfo{title}{{The
  Optically Thick Rotating Magnetic Wind from a Massive White Dwarf Merger
  Product},} \apj, 887, 39, \dodoi{10.3847/1538-4357/ab4e97}

% type= article
\bibitem[{M. {Kilic} {et~al.}(2021){Kilic}, {Kosakowski}, {Moss}, {Bergeron},
  \& {Conly}}]{2021ApJ...923L...6K}
{Kilic}, M., {Kosakowski}, A., {Moss}, A.~G., {Bergeron}, P., \& {Conly}, A.~A.
  2021, \bibinfo{title}{{An Isolated White Dwarf with a 70 s Spin Period},}
  \apjl, 923, L6, \dodoi{10.3847/2041-8213/ac3b60}

% type= book
\bibitem[{H.~J.~G.~L.~M. {Lamers} \& J.~P. {Cassinelli}(1999){Lamers} \&
  {Cassinelli}}]{1999isw..book.....L}
{Lamers}, H. J.~G.~L.~M., \& {Cassinelli}, J.~P. 1999, {Introduction to Stellar
  Winds}

% type= article
\bibitem[{C.~D. {Levermore} \& G.~C. {Pomraning}(1981){Levermore} \&
  {Pomraning}}]{1981ApJ...248..321L}
{Levermore}, C.~D., \& {Pomraning}, G.~C. 1981, \bibinfo{title}{{A flux-limited
  diffusion theory},} \apj, 248, 321, \dodoi{10.1086/159157}

% type= article
\bibitem[{R. {Longland} {et~al.}(2011){Longland}, {Lor{\'e}n-Aguilar},
  {Jos{\'e}}, {Garc{\'\i}a-Berro}, {Althaus}, \& {Isern}}]{2011ApJ...737L..34L}
{Longland}, R., {Lor{\'e}n-Aguilar}, P., {Jos{\'e}}, J., {et~al.} 2011,
  \bibinfo{title}{{Nucleosynthesis during the Merger of White Dwarfs and the
  Origin of R Coronae Borealis Stars},} \apjl, 737, L34,
  \dodoi{10.1088/2041-8205/737/2/L34}

% type= article
\bibitem[{D. {Maoz} {et~al.}(2018){Maoz}, {Hallakoun}, \&
  {Badenes}}]{2018MNRAS.476.2584M}
{Maoz}, D., {Hallakoun}, N., \& {Badenes}, C. 2018, \bibinfo{title}{{The
  separation distribution and merger rate of double white dwarfs: improved
  constraints},} \mnras, 476, 2584, \dodoi{10.1093/mnras/sty339}

% type= article
\bibitem[{P. {Marigo} \& B. {Aringer}(2009){Marigo} \&
  {Aringer}}]{2009A&A...508.1539M}
{Marigo}, P., \& {Aringer}, B. 2009, \bibinfo{title}{{Low-temperature gas
  opacity. {\AE}SOPUS: a versatile and quick computational tool},} \aap, 508,
  1539, \dodoi{10.1051/0004-6361/200912598}

% type= article
\bibitem[{C.~D. {Matzner} \& C.~F. {McKee}(1999){Matzner} \&
  {McKee}}]{1999ApJ...510..379M}
{Matzner}, C.~D., \& {McKee}, C.~F. 1999, \bibinfo{title}{{The Expulsion of
  Stellar Envelopes in Core-Collapse Supernovae},} \apj, 510, 379,
  \dodoi{10.1086/306571}

% type= article
\bibitem[{B.~D. {Metzger}(2017){Metzger}}]{2017LRR....20....3M}
{Metzger}, B.~D. 2017, \bibinfo{title}{{Kilonovae},} Living Reviews in
  Relativity, 20, 3, \dodoi{10.1007/s41114-017-0006-z}

% type= article
\bibitem[{B.~D. {Metzger} {et~al.}(2014){Metzger}, {Hasco{\"e}t}, {Vurm},
  {Beloborodov}, {Chomiuk}, {Sokoloski}, \& {Nelson}}]{2014MNRAS.442..713M}
{Metzger}, B.~D., {Hasco{\"e}t}, R., {Vurm}, I., {et~al.} 2014,
  \bibinfo{title}{{Shocks in nova outflows - I. Thermal emission},} \mnras,
  442, 713, \dodoi{10.1093/mnras/stu844}

% type= article
\bibitem[{F.~C. {Michel}(1969){Michel}}]{1969ApJ...158..727M}
{Michel}, F.~C. 1969, \bibinfo{title}{{Relativistic Stellar-Wind Torques},}
  \apj, 158, 727, \dodoi{10.1086/150233}

% type= article
\bibitem[{L.~M. {Oskinova} {et~al.}(2020){Oskinova}, {Gvaramadze},
  {Gr{\"a}fener}, {Langer}, \& {Todt}}]{2020A&A...644L...8O}
{Oskinova}, L.~M., {Gvaramadze}, V.~V., {Gr{\"a}fener}, G., {Langer}, N., \&
  {Todt}, H. 2020, \bibinfo{title}{{X-rays observations of a
  super-Chandrasekhar object reveal an ONe and a CO white dwarf merger product
  embedded in a putative SN Iax remnant},} \aap, 644, L8,
  \dodoi{10.1051/0004-6361/202039232}

% type= article
\bibitem[{B. {Paxton} {et~al.}(2011){Paxton}, {Bildsten}, {Dotter}, {Herwig},
  {Lesaffre}, \& {Timmes}}]{2011ApJS..192....3P}
{Paxton}, B., {Bildsten}, L., {Dotter}, A., {et~al.} 2011,
  \bibinfo{title}{{Modules for Experiments in Stellar Astrophysics (MESA)},}
  \apjs, 192, 3, \dodoi{10.1088/0067-0049/192/1/3}

% type= article
\bibitem[{C. {Raskin} \& D. {Kasen}(2013){Raskin} \&
  {Kasen}}]{2013ApJ...772....1R}
{Raskin}, C., \& {Kasen}, D. 2013, \bibinfo{title}{{Tidal Tail Ejection as a
  Signature of Type Ia Supernovae from White Dwarf Mergers},} \apj, 772, 1,
  \dodoi{10.1088/0004-637X/772/1/1}

% type= article
\bibitem[{C. {Raskin} {et~al.}(2012){Raskin}, {Scannapieco}, {Fryer},
  {Rockefeller}, \& {Timmes}}]{2012ApJ...746...62R}
{Raskin}, C., {Scannapieco}, E., {Fryer}, C., {Rockefeller}, G., \& {Timmes},
  F.~X. 2012, \bibinfo{title}{{Remnants of Binary White Dwarf Mergers},} \apj,
  746, 62, \dodoi{10.1088/0004-637X/746/1/62}

% type= article
\bibitem[{M.~M. {Ridha Fathima} {et~al.}(2026){Ridha Fathima}, {Almeida},
  {Bulla}, {Coelho}, {Guidorzi}, \& {Rueda}}]{2026JHEAp..5300600R}
{Ridha Fathima}, M.~M., {Almeida}, A. M.~R., {Bulla}, M., {et~al.} 2026,
  \bibinfo{title}{{Optical transients from non-explosive double white-dwarf
  mergers: The case of a central neutron star remnant},} Journal of High Energy
  Astrophysics, 53, 100600, \dodoi{10.1016/j.jheap.2026.100600}

% type= article
\bibitem[{R.~D. {Rohrmann}(2018){Rohrmann}}]{2018MNRAS.473..457R}
{Rohrmann}, R.~D. 2018, \bibinfo{title}{{Rayleigh scattering in dense fluid
  helium},} \mnras, 473, 457, \dodoi{10.1093/mnras/stx2440}

% type= article
\bibitem[{J.~A. {Rueda} {et~al.}(2019){Rueda}, {Ruffini}, {Wang}, {Bianco},
  {Blanco-Iglesias}, {Karlica}, {Lor{\'e}n-Aguilar}, {Moradi}, \&
  {Sahakyan}}]{2019JCAP...03..044R}
{Rueda}, J.~A., {Ruffini}, R., {Wang}, Y., {et~al.} 2019,
  \bibinfo{title}{{Electromagnetic emission of white dwarf binary mergers},}
  \jcap, 2019, 044, \dodoi{10.1088/1475-7516/2019/03/044}

% type= article
\bibitem[{J. {Schwab} {et~al.}(2016){Schwab}, {Quataert}, \&
  {Kasen}}]{2016MNRAS.463.3461S}
{Schwab}, J., {Quataert}, E., \& {Kasen}, D. 2016, \bibinfo{title}{{The
  evolution and fate of super-Chandrasekhar mass white dwarf merger remnants},}
  \mnras, 463, 3461, \dodoi{10.1093/mnras/stw2249}

% type= article
\bibitem[{J. {Schwab} {et~al.}(2012){Schwab}, {Shen}, {Quataert}, {Dan}, \&
  {Rosswog}}]{2012MNRAS.427..190S}
{Schwab}, J., {Shen}, K.~J., {Quataert}, E., {Dan}, M., \& {Rosswog}, S. 2012,
  \bibinfo{title}{{The viscous evolution of white dwarf merger remnants},}
  \mnras, 427, 190, \dodoi{10.1111/j.1365-2966.2012.21993.x}

% type= article
\bibitem[{K.~J. {Shen} {et~al.}(2012){Shen}, {Bildsten}, {Kasen}, \&
  {Quataert}}]{2012ApJ...748...35S}
{Shen}, K.~J., {Bildsten}, L., {Kasen}, D., \& {Quataert}, E. 2012,
  \bibinfo{title}{{The Long-term Evolution of Double White Dwarf Mergers},}
  \apj, 748, 35, \dodoi{10.1088/0004-637X/748/1/35}

% type= article
\bibitem[{M. {Sneep} \& W. {Ubachs}(2005){Sneep} \&
  {Ubachs}}]{2005JQSRT..92..293S}
{Sneep}, M., \& {Ubachs}, W. 2005, \bibinfo{title}{{Direct measurement of the
  Rayleigh scattering cross section in various gases},} \jqsrt, 92, 293,
  \dodoi{10.1016/j.jqsrt.2004.07.025}

% type= article
\bibitem[{M.~F. {Sousa} {et~al.}(2023){Sousa}, {Coelho}, {de Araujo},
  {Guidorzi}, \& {Rueda}}]{2023ApJ...958..134S}
{Sousa}, M.~F., {Coelho}, J.~G., {de Araujo}, J.~C.~N., {Guidorzi}, C., \&
  {Rueda}, J.~A. 2023, \bibinfo{title}{{On the Optical Transients from Double
  White-dwarf Mergers},} \apj, 958, 134, \dodoi{10.3847/1538-4357/ad022f}

% type= article
\bibitem[{J.~K. {Truelove} \& C.~F. {McKee}(1999){Truelove} \&
  {McKee}}]{1999ApJS..120..299T}
{Truelove}, J.~K., \& {McKee}, C.~F. 1999, \bibinfo{title}{{Evolution of
  Nonradiative Supernova Remnants},} \apjs, 120, 299, \dodoi{10.1086/313176}

% type= article
\bibitem[{D.~A. {Verner} {et~al.}(1996){Verner}, {Ferland}, {Korista}, \&
  {Yakovlev}}]{1996ApJ...465..487V}
{Verner}, D.~A., {Ferland}, G.~J., {Korista}, K.~T., \& {Yakovlev}, D.~G. 1996,
  \bibinfo{title}{{Atomic Data for Astrophysics. II. New Analytic Fits for
  Photoionization Cross Sections of Atoms and Ions},} \apj, 465, 487,
  \dodoi{10.1086/177435}

% type= article
\bibitem[{R.~F. {Webbink}(1984){Webbink}}]{1984ApJ...277..355W}
{Webbink}, R.~F. 1984, \bibinfo{title}{{Double white dwarfs as progenitors of R
  Coronae Borealis stars and type I supernovae.},} \apj, 277, 355,
  \dodoi{10.1086/161701}

% type= article
\bibitem[{C. {Wu} {et~al.}(2022){Wu}, {Xiong}, \& {Wang}}]{2022MNRAS.512.2972W}
{Wu}, C., {Xiong}, H., \& {Wang}, X. 2022, \bibinfo{title}{{Formation of
  ultra-massive carbon-oxygen white dwarfs from the merger of carbon-oxygen and
  helium white dwarf pairs},} \mnras, 512, 2972, \dodoi{10.1093/mnras/stac273}

% type= article
\bibitem[{W. {Yuan} {et~al.}(2025){Yuan}, {Dai}, {Feng}, {Jin}, {Jonker},
  {Kuulkers}, {Liu}, {Nandra}, {O'Brien}, {Piro}, {Rau}, {Rea}, {Sanders},
  {Tao}, {Wang}, {Wu}, {Zhang}, {Zhang}, {Ai}, {Buchner}, {Bulbul}, {Chen},
  {Chen}, {Chen}, {Chen}, {Coleiro}, {Coti Zelati}, {Dai}, {Fan}, {Fan},
  {Friedrich}, {Gao}, {Ge}, {Ge}, {Geng}, {Ghirlanda}, {Gianfagna}, {Gou},
  {Guillot}, {Hou}, {Hu}, {Huang}, {Ji}, {Jia}, {Komossa}, {Kong}, {Lan}, {Li},
  {Li}, {Li}, {Li}, {Li}, {Li}, {Ling}, {Liu}, {Liu}, {Liu}, {Liu}, {Luo},
  {Ma}, {Maggi}, {Maitra}, {Marino}, {Ng}, {Pan}, {Rukdee}, {Soria}, {Sun},
  {Tam}, {Thakur}, {Tian}, {Troja}, {Wang}, {Wang}, {Wang}, {Wei}, {Wen}, {Wu},
  {Wu}, {Xiao}, {Xu}, {Xu}, {Xu}, {Xu}, {Yang}, {You}, {Yu}, {Yu}, {Zhang},
  {Zhang}, {Zhang}, {Zhang}, {Zhang}, {Zhang}, {Zhou}, \&
  {Zou}}]{2025SCPMA..6839501Y}
{Yuan}, W., {Dai}, L., {Feng}, H., {et~al.} 2025, \bibinfo{title}{{Science
  objectives of the Einstein Probe mission},} Science China Physics, Mechanics,
  and Astronomy, 68, 239501, \dodoi{10.1007/s11433-024-2600-3}

% type= article
\bibitem[{Y. {Zhong} {et~al.}(2024){Zhong}, {Kashiyama}, {Takasao},
  {Shigeyama}, \& {Fujisawa}}]{2024ApJ...963...26Z}
{Zhong}, Y., {Kashiyama}, K., {Takasao}, S., {Shigeyama}, T., \& {Fujisawa}, K.
  2024, \bibinfo{title}{{The Optically Thick Rotating Magnetic Wind from a
  Massive White Dwarf Merger Product. II. Axisymmetric Magnetohydrodynamic
  Simulations},} \apj, 963, 26, \dodoi{10.3847/1538-4357/ad1f5c}

% type= article
\bibitem[{C. {Zhu} {et~al.}(2013){Zhu}, {Chang}, {van Kerkwijk}, \&
  {Wadsley}}]{2013ApJ...767..164Z}
{Zhu}, C., {Chang}, P., {van Kerkwijk}, M.~H., \& {Wadsley}, J. 2013,
  \bibinfo{title}{{A Parameter-space Study of Carbon-Oxygen White Dwarf
  Mergers},} \apj, 767, 164, \dodoi{10.1088/0004-637X/767/2/164}

\end{thebibliography}
		\bibliographystyle{aasjournalv7}
		
		
		
	\end{document}